\documentclass[twoside,11pt]{article}

\usepackage[preprint]{jmlr2e}
\usepackage{amsmath,mathtools}
\usepackage{booktabs,array,enumitem}
\usepackage{xcolor}
\usepackage{tikz}
\usetikzlibrary{arrows.meta,positioning,calc}
\usepackage{microtype}
\usepackage{xurl}

\hypersetup{
  colorlinks=true,
  linkcolor=blue!45!black,
  citecolor=blue!45!black,
  urlcolor=blue!55!black,
  bookmarksnumbered=true,
  pdftitle={Strongly Polynomial Linear Programming in O(nm\textasciicircum 2 + m\textasciicircum 50) Operations},
  pdfauthor={Yanyi Li, Jinqi Tang, Cong Fang}
}

\numberwithin{equation}{section}
\allowdisplaybreaks[2]
\setlist{topsep=3pt,itemsep=2pt,parsep=0pt,leftmargin=2em}

\renewenvironment{proof}[1][Proof]{\par\noindent{\bf #1.\ }}{\hfill\BlackBox\\[2mm]}

\DeclareRobustCommand{\cbadge}[1]{\tikz[baseline=(c.base)]{\node[draw=blue!45!black,fill=blue!6,circle,inner sep=1pt,minimum size=1.15em,font=\scriptsize\bfseries,text=blue!45!black](c){#1};}}

\newcounter{algorithm}
\renewcommand{\thealgorithm}{\arabic{algorithm}}
\newcommand{\acomment}[1]{\hfill{\footnotesize\textcolor{black!62}{$\triangleright$\;#1}}}
\newenvironment{algfloat}[2]{%
  \begin{figure}[t]
  \refstepcounter{algorithm}\label{#2}%
  \hrule height 0.85pt\vspace{3pt}
  \noindent\textbf{Algorithm~\thealgorithm:} #1\vspace{2.5pt}
  \hrule height 0.4pt\vspace{3pt}
  \small
}{%
  \vspace{3pt}\hrule height 0.85pt
  \end{figure}
}

\ShortHeadings{Strongly Polynomial Linear Programming in $O(nm^2+m^{50})$ Operations}{Li, Tang, and Fang}
\firstpageno{1}

\begin{document}

\title{Strongly Polynomial Linear Programming\\ in $O(nm^2 + m^{50})$ Operations}

\author{\name Yanyi Li\thanks{Equal contribution.} \email liyanyi26@stu.pku.edu.cn \\
        \name Jinqi Tang\footnotemark[1] \email tangjinqi74@gmail.com \\
        \name Cong Fang\thanks{Corresponding author.} \email fangcong@pku.edu.cn \\
        \addr Peking University}

\maketitle
\thispagestyle{plain}
\setcounter{footnote}{0}

\begin{abstract}
Linear programming is a cornerstone of optimization, yet classical polynomial-time methods depend on the binary encoding length of the input data. Answering Smale's ninth problem, \citet{openai2026} recently gave the first deterministic strongly polynomial algorithm for general linear programs $\max\{c^{\mathsf T}x : Ax\le b\}$ with arbitrary real coefficients $A\in\mathbb{R}^{m\times n}$, $b\in\mathbb{R}^m$, and $c\in\mathbb{R}^n$. Writing $N=\Theta(m+n)$ for the combined problem dimension, their construction traverses $O(N^{60}\log(NR+1))$ search-tree nodes per price search and incurs a large polynomial total operation count. In this paper, we present a deterministic strongly polynomial algorithm that runs in $O(nm^2 + m^{50})$ total exact arithmetic, comparison, and charged control operations for $m\ge 1$, while reducing the search-tree size to $O(m^{36}\log(mR+1))=O(m^{40})$ and maintaining intermediate rational bit lengths polynomial in the input length and dimension. Our speedup combines four components: augmented column-space reduction, strong numerical calibration oracles, star-network pricing with payable contraction, and contracted history via shared one-dimensional pairwise sources.
\end{abstract}


\vspace{0.55em}
\noindent\textbf{AI Usage.}\enspace
The research was led and directed by the authors. Certain core content was produced by our laboratory's agent system. GPT-6 Astra assisted with the proofs and verified their correctness. Gemini-4 Neon assisted with organizing and refining the presentation of the content. The authors have reviewed these statements and followed the overall structure of the proofs.

\section{Introduction}
\label{intro:main}

Linear programming asks to maximize a linear objective subject to linear inequalities:
\begin{equation}
  \max\{c^{\mathsf T}x : Ax\le b\},
  \qquad A\in\mathbb{R}^{m\times n},\quad b\in\mathbb{R}^m,\quad c\in\mathbb{R}^n.
  \label{intro:lp}
\end{equation}
The classical simplex method \citep{dantzig1951} performs well in practice, yet classical pivot rules can require $2^{\Omega(n)}$ iterations in the worst case \citep{kleeMinty1972}. On rational data of binary encoding length $L$, the ellipsoid method \citep{khachiyan1979,khachiyan1980} established the first polynomial-time bound of $O(n^4 L)$ arithmetic operations, and interior-point methods \citep{karmarkar1984,renegar1988} improved this to $O(n^{3.5} L)$ arithmetic operations (and $O(\sqrt{m+n}\,L)$ iterations). Because all such weakly polynomial bounds grow with the bit length $L$, \citet{megiddo1982,megiddo1983} and \citet{tarjan1984} asked whether the number of arithmetic operations can be bounded solely by a polynomial in the dimensions $m$ and $n$, a question highlighted as Smale's ninth problem \citep{smale1998}.

Recently, \citet{openai2026} resolved this problem affirmatively by giving a deterministic strongly polynomial algorithm for arbitrary real inputs. Writing $N=\Theta(m+n)$, a single recursive price search in \citet{openai2026} traverses $O(N^{60}\log(NR+1))$ search-tree nodes, and expanding the full deterministic implementation yields a very large total operation bound of $O(N^{797})$.\footnote{This explicit exponent is our derivation from expanding the deterministic implementation of \citet{openai2026}; see Appendix~\ref{oa:complete}.} This motivates our central question: how sharply can the polynomial complexity of general strongly polynomial linear programming be reduced?

In this paper, we answer this question by improving both the search-tree size and the total deterministic operation count, while making the dependence on the number of variables $n$ linear. Our main result is stated below in terms of the formal LP problem and exact certificate specification given in Definition~\ref{def:lp-problem}.

\begin{theorem}[Strongly polynomial LP in $O(nm^2+m^{50})$ operations]
\label{intro:thm-main}
For any linear programming instance of Definition~\ref{def:lp-problem} with $m\ge 1$ constraints and $n$ variables, Algorithm~\ref{alg:top} deterministically returns an exact optimality, unboundedness, or infeasibility certificate in
\begin{equation}
  T_{\mathrm{tot}}(m,n)=O(nm^2 + m^{50})
  \label{intro:total}
\end{equation}
total exact scalar arithmetic, comparison, copy, and charged bit-level control operations. On rational inputs of binary length $L_{\mathrm{in}}$, every intermediate rational scalar has bit length $\operatorname{poly}(m,n,L_{\mathrm{in}})$, and all generated control data have bit length $\operatorname{poly}(m)$.
\end{theorem}

Table~\ref{intro:table-compare} compares our bounds directly against \citet{openai2026}. Throughout the paper, $\log$ and $\ln$ denote the natural logarithm, and $\log_2$ denotes the base-$2$ logarithm.

\begin{table}[htbp]
\centering
\small
\renewcommand{\arraystretch}{1.22}
\begin{tabular}{>{\raggedright\arraybackslash}p{0.18\linewidth} >{\raggedright\arraybackslash}p{0.44\linewidth} >{\raggedright\arraybackslash}p{0.29\linewidth}}
\toprule
Algorithm & Search-tree nodes (per search) & Total operations (full LP) \\
\midrule
\citet{openai2026} & $O\bigl((m+n)^{60}\log((m+n)R+1)\bigr)$ & $O\bigl((m+n)^{797}\bigr)^\dagger$ \\
This work & $O\bigl(m^{36}\log(mR+1)\bigr)=O(m^{40})$ & $O(nm^2+m^{50})$ \\
\bottomrule
\end{tabular}
\vspace{3pt}
\begin{minipage}{0.94\linewidth}
\footnotesize
$^\dagger$ \citet[Section~6.6]{openai2026} explicitly reports the search-tree bound $O(N^{60}\log(NR+1))$ for $N=\Theta(m+n)$, but does not state an explicit exponent for the total operation count; the $O((m+n)^{797})$ bound is derived in Appendix~\ref{oa:complete}.
\end{minipage}
\caption{Comparison of search-tree size and total deterministic complexity for $\max\{c^{\mathsf T}x:Ax\le b\}$ with $A\in\mathbb{R}^{m\times n}$ ($m\ge 1$).}
\label{intro:table-compare}
\end{table}

\subsection{Overview}
\label{intro:overview}

\begin{figure}[t]
\centering
\resizebox{\linewidth}{!}{%
\begin{tikzpicture}[
  font=\footnotesize,
  >=Stealth,
  box/.style={draw=black!65, rounded corners=2pt, align=center, inner sep=4pt, fill=black!3},
  accentbox/.style={draw=blue!45!black, rounded corners=2pt, align=center, inner sep=4pt, fill=blue!4},
  tnode/.style={circle, draw=black!75, fill=white, inner sep=0pt, minimum size=5.5pt},
  leaf/.style={rectangle, draw=black!75, fill=black!15, inner sep=0pt, minimum size=5.5pt},
  tag/.style={draw=blue!45!black, fill=blue!7, circle, inner sep=0.8pt, minimum size=1.15em, font=\scriptsize\bfseries, text=blue!45!black},
  lbl/.style={font=\scriptsize, align=left, text=black!85}
]

\node[font=\small\bfseries] at (-3.55, 3.65) {\citet{openai2026}};
\node[box, minimum width=3.9cm] (oa-in) at (-3.55, 2.95) {Raw LP $(m,n)$ $\;\to\;$ $N=\Theta(m+n)$};

\node[tnode] (oa-r) at (-4.55, 1.95) {};
\node[tnode] (oa-m1) at (-5.35, 1.05) {};
\node[tnode] (oa-m2) at (-3.75, 1.05) {};
\node[leaf]  (oa-l1) at (-5.80, 0.15) {};
\node[leaf]  (oa-l2) at (-4.90, 0.15) {};
\node[leaf]  (oa-l3) at (-4.20, 0.15) {};
\node[leaf]  (oa-l4) at (-3.30, 0.15) {};
\draw[black!70] (oa-r)--(oa-m1) (oa-r)--(oa-m2)
                (oa-m1)--(oa-l1) (oa-m1)--(oa-l2)
                (oa-m2)--(oa-l3) (oa-m2)--(oa-l4);
\draw[->,black!60] (oa-in.south) ++(-1.0,0) -- (oa-r.north);

\node[lbl, anchor=west] (oa-n1) at (-3.15, 1.90) {Exact LP pricing\\[-1pt]Sign-only payoffs};
\node[lbl, anchor=west] (oa-n2) at (-3.15, 1.05) {Full $\le 5$D cell\\[-1pt]arrangements};
\node[lbl, anchor=west] (oa-n3) at (-3.15, 0.15) {Zero-step leaf\\[-1pt]$\Lambda=\Theta(N^{27})$};
\draw[->,black!45,densely dotted] (oa-n1.west) -- (oa-r.east);
\draw[->,black!45,densely dotted] (oa-n2.west) -- (oa-m2.east);
\draw[->,black!45,densely dotted] (oa-n3.west) -- (oa-l4.east);

\node[box, minimum width=4.8cm] (oa-bot) at (-3.55, -0.75) {Sign-only oracle $\;\cdot\;$ Tree $O(N^{60}\log(NR))$\\[-1pt]Total $O((m+n)^{797})$};

\draw[dashed, black!35] (-0.45, 3.85) -- (-0.45, -1.15);

\node[font=\small\bfseries, text=blue!45!black] at (3.55, 3.65) {This Work};
\node[accentbox, minimum width=4.4cm] (our-in) at (3.55, 2.95) {$B=\binom{A}{c^{\mathsf T}}$ col-space $\;\to\;$ $N'=O(m)$};
\node[tag] at ($(our-in.west)+(-0.32,0)$) {1};

\node[tnode, draw=blue!45!black] (r)  at (2.25, 1.95) {};
\node[tnode, draw=blue!45!black] (m1) at (1.45, 1.05) {};
\node[tnode, draw=blue!45!black] (m2) at (3.05, 1.05) {};
\node[leaf,  draw=blue!45!black, fill=blue!18] (l1) at (1.00, 0.15) {};
\node[leaf,  draw=blue!45!black, fill=blue!18] (l2) at (1.90, 0.15) {};
\node[leaf,  draw=blue!45!black, fill=blue!18] (l3) at (2.60, 0.15) {};
\node[leaf,  draw=blue!45!black, fill=blue!18] (l4) at (3.50, 0.15) {};
\draw[blue!45!black] (r)--(m1) (r)--(m2) (m1)--(l1) (m1)--(l2) (m2)--(l3) (m2)--(l4);
\draw[->,blue!45!black] (our-in.south) ++(-1.3,0) -- (r.north);

\draw[densely dashed, black!45] (0.65, 1.50) -- (3.75, 1.50);
\node[font=\tiny, text=black!65, anchor=south west] at (0.62, 1.52) {201 bands};

\node[tag] (b3) at (4.02, 1.95) {3};
\node[lbl, anchor=west] at (4.28, 1.95) {Star-network pricing\\[-1pt]Payable contraction ($\gamma_*<\tfrac{3}{4}$)};
\draw[->,blue!45!black!70,densely dotted] (b3.west) -- (r.east);

\node[tag] (b4) at (4.02, 1.05) {4};
\node[lbl, anchor=west] at (4.28, 1.05) {Quantized walls \& 1D sources\\[-1pt]Shared $\ell$-edge idx $O(N^{\ell+1})$};
\draw[->,blue!45!black!70,densely dotted] (b4.west) -- (m2.east);

\node[tag] (b2) at (4.02, 0.15) {2};
\node[lbl, anchor=west] at (4.28, 0.15) {Numerical oracle ($N^8,\Lambda=N^4$)\\[-1pt]$O(\log N)$ jump \& polishing};
\draw[->,blue!45!black!70,densely dotted] (b2.west) -- (l4.east);

\node[accentbox, minimum width=5.3cm] (our-bot) at (3.55, -0.75) {Shared registry $\;\cdot\;$ Tree $O(m^{40})$\\[-1pt]Total $O(nm^2 + m^{50})$};

\end{tikzpicture}%
}
\caption{Search-tree maintenance in \citet{openai2026} (left) versus our architecture (right), illustrating the four core contributions \cbadge{1}--\cbadge{4} developed in Sections~\ref{sec:col-reduction}--\ref{sec:alg-history}.}
\label{fig:arch-compare}
\end{figure}
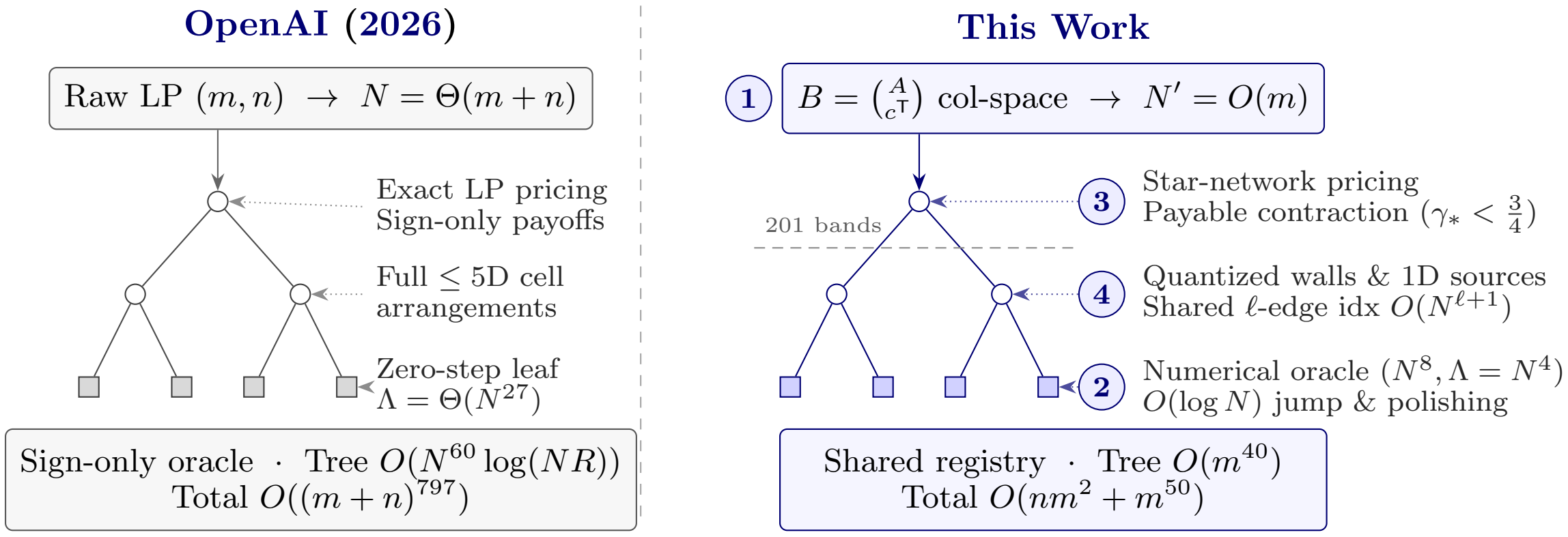

Like \citet{openai2026}, our core solver reduces linear programming to deciding, for a homogenized orthogonal subspace pair $W=V\oplus V^\perp$, which side of each coordinate admits a nonnegative witness vector. Diagonal rescalings act as price queries $p$, and online minor calibration compresses arbitrary subdeterminant ratios into short rational substitutes so each query works on dimension-bounded rational data. Figure~\ref{fig:arch-compare} contrasts the search-tree maintenance of \citet{openai2026} with our architecture across our four core contributions, which also structure Section~\ref{sec:alg}.

Our four contributions correspond directly to badges \cbadge{1}--\cbadge{4} in Figure~\ref{fig:arch-compare}:

\paragraph{\cbadge{1} Augmented column-space reduction (Section~\ref{sec:col-reduction}).}
The free-variable program~\eqref{intro:lp} depends on $x\in\mathbb{R}^n$ only through the $(m+1)$-dimensional vector $(Ax, c^{\mathsf T}x)$. Applying exact fraction-free Gaussian elimination to the augmented matrix $B=\binom{A}{c^{\mathsf T}}$ extracts a column basis $J$ of size at most $m+1$ in $O(nm^2)$ operations, reducing the working dimension from $\Theta(m+n)$ to $O(m)$ while preserving all exact certificates in $O(n)$ post-processing. Sharing a single calibration registry across support-restriction steps caps global search attempts at $O(m^2\log m)$.

\paragraph{\cbadge{2} Strong numerical calibration oracle (Section~\ref{sec:alg-oracle}).}
Instead of sign-only oracle feedback, our calibration port builds a balanced short rational row basis via divide-and-conquer frame orthogonalization and outputs its orthogonal projection block $P$. This cuts demand bit length from $\Theta(N^{27})$ to $\Lambda=N^{4+o(1)}$, defines computable primal--dual robust simplices yielding a one-shot $O(\log N)$ confidence jump, and supports paired-control and remote-shadow credit polishing---all in $N^{8+o(1)}$ operations per service.

\paragraph{\cbadge{3} Star-network pricing and payable contraction (Section~\ref{sec:alg-market}).}
Inside the recursive price search, $q$-slot experts evaluate a rank-corrected potential and settle on paid rational feedback $\xi_i\approx\tanh((\ln 2)(x_i-p_i)/2)$. Two-round directional quantization replaces exact LP pricing by constant-round monotone difference-of-convex steps solved via star-network minimum-cost flows in $N^{q+2+o(1)}$ operations. Payable truncated-power refund contracts guarantee capital conservation while contracting log-refund sensitivity by $\gamma_*<3/4$ per level.

\paragraph{\cbadge{4} Contracted history and pairwise sources (Section~\ref{sec:alg-history}).}
Rather than maintaining full $5$D arrangements, we quantize cumulative wall weights within each subtree and summarize completed roots into one-dimensional exact source accounts over absolute demands and pairwise differences. Separating exact sources from piecewise-constant query views avoids multiplicative drift, connected $\ell$-edge left subtrees let all $N^{q+1}$ tuples share $O(N^{\ell+1})$ range indexes, and a $201$-band schedule over six local policies ($q=2,\dots,7$) closes the core exponent strictly below $50$.

\subsection{Related work}
\label{intro:related}

\paragraph{Pivot and weakly polynomial methods.}
Dantzig's simplex method \citep{dantzig1951} moves along polyhedral edges between feasible bases; while classic pivot rules incur $2^{\Omega(n)}$ worst-case steps \citep{kleeMinty1972}, smoothed analysis explains its strong practical performance via polynomial expected complexity under random perturbations \citep{spielmanTeng2004}. Weakly polynomial worst-case bounds began with Khachiyan's ellipsoid method \citep{khachiyan1979,khachiyan1980,gls1988} in $O(n^4 L)$ arithmetic operations, followed by Karmarkar's projective algorithm \citep{karmarkar1984} and path-following interior-point methods \citep{renegar1988,nesterovNemirovskii1994} running in $O(n^{3.5} L)$ operations. However, tropical and geometric obstructions show that neither log-barrier nor general self-concordant interior-point path-following methods can be strongly polynomial \citep{allamigeon2018,allamigeon2022}.

\paragraph{Strongly polynomial algorithms for structured linear programs.}
Prior to general strongly polynomial LP, strongly polynomial bounds were established for restricted classes of constraint matrices. \citet{tardos1985,tardos1986} removed dependence on the right-hand side and objective, giving strongly polynomial algorithms whenever the constraint matrix has polynomial encoding length. \citet{megiddo1983,megiddo1984} solved fixed-dimensional LPs in linear time and two-variable-per-inequality feasibility in strongly polynomial time, later extended to matrices with at most two nonzeros per row or column \citep{dadush2024two}. A parallel line of work parameterized iteration counts by geometric condition measures and circuit imbalance \citep{vavasisYe1996,dadush2024scaling}.

\paragraph{General strongly polynomial LP and algorithmic tools.}
\citet{openai2026} resolved Smale's ninth problem by combining online minor calibration with recursive wealth-based price search, building on lattice basis reduction \citep{lll1982}, nearest-plane decoding \citep{babai1986}, sign-preserving weight compression \citep{frankTardos1987}, and recursive search for max-norm contractions \citep{soleymaniFarina2026}. Our work retains the overall calibration-to-recovery pipeline of \citet{openai2026} and introduces the four improvements \cbadge{1}--\cbadge{4} summarized above to reduce the complexity from $O((m+n)^{797})$ to $O(nm^2+m^{50})$.

\subsection{Organization}
\label{intro:org}

Section~\ref{sec:prelim} defines the LP problem, computation model, homogenized subspaces, and core notation. Section~\ref{sec:alg} presents our complete algorithm, organized into four subsections matching contributions \cbadge{1}--\cbadge{4} (Algorithms~\ref{alg:top}--\ref{alg:search}). Section~\ref{sec:sketch} gives a structured proof sketch of Theorem~\ref{intro:thm-main}, stating the main analytical theorems across the same four layers. Section~\ref{sec:proof-complete} supplies the exact accounting, band-by-band cost exponents, and complete proof of Theorem~\ref{intro:thm-main}. Appendix~\ref{oa:complete} derives the $O((m+n)^{797})$ expansion of \citet{openai2026}; Appendices~\ref{app:co-proofs} and~\ref{app:mh-proofs} contain complete proofs of all deferred calibration, market, and history theorems; and Appendix~\ref{app:verify} describes our exact-arithmetic verification algorithm and summarizes the certified policies and $201$-band schedule.

\section{Preliminaries}
\label{sec:prelim}

We formalize the linear programming problem, computation model, homogenized subspace representation, and notation used throughout the paper.

\begin{definition}[Linear programming and exact certificates]
\label{def:lp-problem}
Given explicit real data $A\in\mathbb{R}^{m\times n}$, $b\in\mathbb{R}^m$, and $c\in\mathbb{R}^n$ with $m\ge 1$, the \emph{exact linear programming problem} asks for one of three exact certificates for $\max\{c^{\mathsf T}x : Ax\le b\}$:
\begin{enumerate}[label=\textup{(\roman*)}]
  \item \emph{Finite optimum:} a strictly complementary primal--dual pair $x\in\mathbb{R}^n$, $y\in\mathbb{R}^m$ satisfying
  \[
    s=b-Ax\ge 0,\qquad y\ge 0,\qquad A^{\mathsf T}y=c,\qquad s^{\mathsf T}y=0,\qquad s+y>0;
  \]
  \item \emph{Unbounded objective:} a feasible point $x\in\mathbb{R}^n$ and an improving ray $r_{\mathrm{ray}}\in\mathbb{R}^n$ satisfying $Ax\le b$, $A r_{\mathrm{ray}}\le 0$, and $c^{\mathsf T}r_{\mathrm{ray}}>0$;
  \item \emph{Infeasibility:} a Farkas multiplier $y\in\mathbb{R}^m$ satisfying $y\ge 0$, $A^{\mathsf T}y=0$, $b^{\mathsf T}y<0$, and $|\operatorname{supp} y|\le 1+\operatorname{rank} A$.
\end{enumerate}
\end{definition}

\paragraph{Computation model.}
Following \citet{bss1989} and \citet{openai2026}, we use a uniform sequential model. Scalar inputs are accessed solely through exact addition, subtraction, multiplication, division by a nonzero scalar, comparison, and copying, with constants $0$ and $1$. Control operations on indices, integers, and explicitly generated short rationals are charged at bit cost. On rational inputs of total binary length $L_{\mathrm{in}}$, a strongly polynomial algorithm must execute $\operatorname{poly}(m,n)$ total operations independent of $L_{\mathrm{in}}$, maintain $\operatorname{poly}(m,n,L_{\mathrm{in}})$ bit lengths for all intermediate rational scalars involving the input data, and keep all generated control data within $\operatorname{poly}(m,n)$ bits.

\paragraph{Homogenized orthogonal subspaces and circuits.}
Using the exact reductions of \citet[Section~3]{openai2026}, solving Definition~\ref{def:lp-problem} reduces to $O(1)$ side-decision problems on a homogenized orthogonal subspace pair $W=V\oplus V^\perp$ in working dimension $N$. Each coordinate $i\in[N]$ belongs to a unique true side $h^*(i)\in\{-1,+1\}$, indicating whether $V$ (side $+1$) or $V^\perp$ (side $-1$) contains a nonnegative vector positive at coordinate $i$.

A \emph{circuit} $\Gamma\in\mathcal{C}(U)$ is a nonzero nonnegative vector of inclusion-minimal support in $V$ or $V^\perp$; every coordinate is covered by at least one true circuit. We write $s=(i,h)$ for a coordinate-side slot. Diagonal rescalings $D(p)_{i,h}=2^{-hp_i}$ act as price vectors $p\in\mathbb{R}^N$.

\paragraph{Demands and weighted potentials.}
Within any restart-free calibration phase, a hidden state $\theta\in\Theta_0(U)$ assigns each true circuit $\Gamma$ unrounded demands $\alpha_s\in[1,R]$ with integer indices $a_s=\lfloor\alpha_s\rfloor$ and demand bit length
\begin{equation}
  \Lambda=1+\lceil\log_2(NR+1)\rceil=\operatorname{poly}(N).
  \label{eq:prelim-lambda}
\end{equation}
For a circuit $\Gamma$ on side $h$, define its unweighted Gibbs potential and Gibbs distribution at price $p$ by
\begin{equation}
  \Psi_\Gamma(p)=\log_2\sum_{i\in\Gamma} 2^{\alpha_i-h p_i},
  \qquad
  \pi_{\Gamma,i}(p)=\frac{2^{\alpha_i-h p_i}}{\sum_{j\in\Gamma} 2^{\alpha_j-h p_j}}.
  \label{eq:prelim-gibbs}
\end{equation}
Given a probability measure $\varrho$ on $\Gamma$ with $\varrho_i\ge 2^{-A_d}$ and nonnegative signed coordinate credits $g=(g^+,g^-)\ge 0$, our core quantitative success predicate tracks the weighted potential
\begin{equation}
  L_{\varrho,g}(x)=\log_2\sum_{s=(i,h)} \varrho_s 2^{\alpha_s-h x_i+g_s}.
  \label{eq:prelim-L}
\end{equation}
Driving $L_{\varrho,g}(x)\le t_0-s_0$ at the root under the uniform slot measure certifies $\alpha_s-h^*(i)x_i\le 0$ for every true slot, recovering all true sides $h^*$.

\paragraph{Notation summary.}
Throughout the paper, $m\ge 1$ and $n$ always denote the constraint and variable counts of~\eqref{intro:lp}, while $N$ denotes the homogenized working dimension ($N'=O(m)$ after preprocessing). We reserve $B=\binom{A}{c^{\mathsf T}}$ for the augmented matrix, $\widehat{B}$ for a calibrated short row basis, $P$ for its positive orthogonal projection block, $r_q$ for the expert-tree branching factor of policy $q\in\{2,\dots,7\}$, and $\textsf{F},\textsf{W},\textsf{C}$ for the three history modes.

\section{Algorithm}
\label{sec:alg}

This section presents our complete strongly polynomial algorithm, separated from its analysis and organized according to the four architectural components \cbadge{1}--\cbadge{4} in Figure~\ref{fig:arch-compare}: augmented column-space reduction and top-level control (Section~\ref{sec:col-reduction}), the strong numerical calibration oracle (Section~\ref{sec:alg-oracle}), star-network market pricing and payable contraction (Section~\ref{sec:alg-market}), and contracted history with shared one-dimensional pairwise sources (Section~\ref{sec:alg-history}).

\subsection{Augmented column-space reduction}
\label{sec:col-reduction}

Before invoking the recursive market solver, we compress the variable count from $n$ to at most $m+1$. Given an instance of Definition~\ref{def:lp-problem}, form the augmented constraint--objective matrix
\begin{equation}
  B=\begin{pmatrix}A \\ c^{\mathsf T}\end{pmatrix}\in\mathbb{R}^{(m+1)\times n},
  \qquad r_B:=\operatorname{rank}(B)\le m+1.
  \label{eq:aug-B}
\end{equation}
Applying exact fraction-free (Bareiss) Gaussian elimination across the columns of $B$ extracts a column basis $J\subseteq[n]$ of size $r_B$ satisfying $\operatorname{im}(B_J)=\operatorname{im}(B)$, defining the reduced program
\begin{equation}
  \max_{z\in\mathbb{R}^{r_B}}\{c_J^{\mathsf T}z : A_J z\le b\}.
  \label{eq:reduced-lp}
\end{equation}
Appending $c^{\mathsf T}$ to $A$ ensures that no unbounded improving direction in $\ker A$ is lost. Because~\eqref{eq:reduced-lp} has $m$ constraints and at most $m+1$ variables, its homogenized working dimension is $N'=\max\{\Theta(m),N_*\}=O(m)$ (padding instances below a fixed dimension threshold $N_*$ with zero dummy variables).

\begin{algfloat}{Top-Level Strongly Polynomial LP Solver}{alg:top}
\textbf{Input:} $A\in\mathbb{R}^{m\times n}$, $b\in\mathbb{R}^m$, $c\in\mathbb{R}^n$ ($m\ge 1$).\\
\textbf{Output:} Exact certificate of Definition~\ref{def:lp-problem}.
\begin{enumerate}[leftmargin=1.8em,itemsep=1.5pt]
  \item $B\leftarrow\binom{A}{c^{\mathsf T}}$; \ $J\leftarrow\texttt{BareissBasis}(B)$ \acomment{$|J|=r_B\le m+1$ in $O(nm^2)$ ops}
  \item Form reduced LP $\max\{c_J^{\mathsf T}z:A_Jz\le b\}$ \acomment{working dimension $N'=\max\{\Theta(m),N_*\}$}
  \item \textbf{for} each homogenized instance $W=V\oplus V^\perp$ in \citet[Section~3]{openai2026} \textbf{do}
  \begin{enumerate}[leftmargin=1.5em,itemsep=1pt]
    \item $\mathcal{R}\leftarrow\varnothing$, \ $Z\leftarrow\varnothing$ \acomment{shared minor registry \& zero-restricted set}
    \item \textbf{repeat}
    \begin{itemize}[leftmargin=1.2em,itemsep=0.5pt]
      \item $p_{\mathrm{out}}\leftarrow\texttt{PriceSearch}(W|_Z,\mathcal{R})$ \acomment{Algorithm~\ref{alg:search}}
      \item \textbf{if} calibration rejects: append new dissociated seed to $\mathcal{R}$ \acomment{keep $Z$}
    \end{itemize}
    \item \textbf{until} phase finishes without restart
    \item $h^*\leftarrow\operatorname{sgn}(p_{\mathrm{out}})$ \acomment{true coordinate sides}
    \item Greedily add $i\notin Z$ to $Z$ via Schur complements over $\mathcal{R}$ until $\dim(W|_Z)=1$
    \item Recover minimal-support witness by exact linear algebra
  \end{enumerate}
  \item Lift reduced certificate to $\mathbb{R}^n$ via $x_J=z$, $x_{J^c}=0$ and \textbf{return} \acomment{Proposition~\ref{prop:col-reduction}}
\end{enumerate}
\end{algfloat}

Algorithm~\ref{alg:top} orchestrates the full solve over $O(1)$ homogenized feasibility instances. Crucially, when restricting coordinates $Z$ to zero during support recovery, every minor of the Schur-complement basis of $V|_Z$ is a ratio of two already-registered raw minors of $V$, and $V^\perp$ restricts directly to raw rows. Algorithm~\ref{alg:top} therefore retains a single shared calibration registry $\mathcal{R}$ across all $O(N')$ coordinate restrictions instead of restarting calibration from scratch.

\subsection{Strong numerical calibration oracle}
\label{sec:alg-oracle}

Online minor calibration replaces arbitrary subdeterminant magnitudes $|\det A_u|$ with short rational proxies $f_u$ decoded via Babai nearest-plane against the current seed scales in $\mathcal{R}$; any minor that fails decoding enlarges the dissociated seed set and triggers a phase restart.

Rather than querying sign constraints via iterative raw-minor pivots, our calibration service (Algorithm~\ref{alg:service}) extracts full numerical geometry at any price $p$ in four stages:
\begin{enumerate}[label=\textup{(\roman*)}]
  \item \emph{Balanced cold matrix and robust simplices:} \texttt{ColdMatrix}$(p,\mathcal{R})$ recursively constructs an approximately orthonormal row frame via divide-and-conquer Gram--Schmidt and numerical maximum-volume column selection (Section~\ref{sec:sketch-cal}), returning a short rational row basis $\widehat{B}$ with an identity block, basic entries below $2$, output grid precision $E_{\mathrm{out}}=16+(K+2)L_N=O(\log N)$ (common denominator $2^{E_{\mathrm{out}}}=N^{O(1)}$), and all single-swap minors cached. Forming $\Pi=\widehat{B}^{\mathsf T}(\widehat{B}\widehat{B}^{\mathsf T})^{-1}\widehat{B}$ and its positive principal block $P=E_+^{\mathsf T}\Pi E_+$ defines the computable \emph{robust simplices}
  \begin{equation}
  \begin{split}
    S_+(p)&=\bigl\{q^+\ge 0 : \mathbf{1}^{\mathsf T}q^+=1,\; \|(I-P)q^+\|_\infty\le \varepsilon_{\mathrm{ora}}\bigr\},\\
    S_-(p)&=\bigl\{q^-\ge 0 : \mathbf{1}^{\mathsf T}q^-=1,\; \|Pq^-\|_\infty\le \varepsilon_{\mathrm{ora}}\bigr\},
  \end{split}
  \label{co:robust-sets}
  \end{equation}
  where $L_N=\lceil\log_2(N+2)\rceil$ and $\varepsilon_{\mathrm{ora}}=2^{-K L_N}$ for fixed integer $K=2\lceil C_B\rceil+8$ (bound to the leaf slack schedule in Section~\ref{sec:proof-cal}). Using the exact Gram lift $G=\widehat{B}\widehat{B}^{\mathsf T}$ (Proposition~\ref{co:caps}, Appendix~\ref{app:co-ellipsoid}), solving $2N$ short linear programs via the rational-factor ellipsoid method (Lemma~\ref{co:value}) yields coordinatewise upper caps $a_i=\max_{S_+(p)}q_i^+$ and $b_i=\max_{S_-(p)}q_i^-$.
  \item \emph{One-shot leaf confidence jump:} in leaf mode, flooring $\widehat{a}_i=\max\{a_i,\varepsilon_{\mathrm{ora}}\}$ and $\widehat{b}_i=\max\{b_i,\varepsilon_{\mathrm{ora}}\}$ gives the integer step
  \begin{equation}
    \Delta p_i=\left\lfloor\frac{1}{2}\log_2\frac{\widehat{a}_i}{\widehat{b}_i}\right\rfloor,
    \label{co:jump-formula}
  \end{equation}
  which moves $p\leftarrow p+\Delta p$ by $\|\Delta p\|_\infty=O(\log N)$, earns a three-unit potential reserve for subsequent polishing, and refreshes $\widehat{B},\Pi,P$ at the updated price $p$ before paired-domain optimization.
  \item \emph{Independent paired controls and remote shadows:} over independent controls $v^+,v^-\in[\lambda,U\lambda]^n$ ($U=N+1$) driving $\Delta p=4[I,-I]\Pi(v^+,v^-)$, Algorithm~\ref{alg:service} maximizes $\lambda$ over a $(2n+1)$-variable cofactor-stability polytope $\mathcal{P}$ (Appendix~\ref{app:co-service}) and scales the solution to grid $\rho$:
  \begin{equation}
    \lambda_{\mathrm{out}}=\rho\left\lfloor\frac{\lambda_{\mathrm{best}}}{2\rho}\right\rfloor,
    \qquad
    v_{\mathrm{out}}^\pm=\frac{\lambda_{\mathrm{out}}}{\lambda_{\mathrm{best}}}v_{\mathrm{best}}^\pm.
    \label{co:half-grid}
  \end{equation}
  To capture larger scales, it also probes a finite remote menu of $O(\log N)$ dyadic scales
  \begin{equation}
    I=W_h(0)\cup W_{h+1}(J(\lambda_{\mathrm{best}}))\cup W_h(J_{\mathrm{cap}})
    \qquad (h=L_N),
    \label{co:remote-scales}
  \end{equation}
  building one cold matrix at $q_0=p+\lambda z_0$ per scale and updating all $2N$ coordinate shadows $q_0\pm\lambda e_i$ using only cached single-swap minors.
  \item \emph{Signed credit merging:} the original credits $(p,g^+,g^-)$ (with three-unit reserve) are merged with the best paired and remote candidates ($A_j=\min_{i,h}g_i^h+E_j-A_d$) via envelope endpoints
  \[
    L_i=\min\{p_i-g_i^+,p_i^1-A_1,p_i^2-A_2\}-1,
    \qquad
    U_i=\max\{p_i+g_i^-,p_i^1+A_1,p_i^2+A_2\}+1,
  \]
  and an optional two-endpoint cross-check at $(p-g^+,p+g^-)$ (Theorem~\ref{co:joint}), snapping to grid $\rho$ while preserving the full weighted predicate
  \begin{equation}
    \sum_i \varrho_i 2^{\alpha_i-h p_i^{\mathrm{out}}+g_i^{\mathrm{out},h}}\le \frac{2\cdot 3}{8}\,2^{t-s_d}\le 2^{t-s_d}.
    \label{co:hull}
  \end{equation}
\end{enumerate}

\begin{algfloat}{Strong Numerical Calibration Service (\texttt{StrongService})}{alg:service}
\textbf{Input:} $(p,g^+,g^-)$, shared registry $\mathcal{R}$, mode $\in\{\text{leaf},\text{internal}\}$.\\
\textbf{Output:} Polished $(p^{\mathrm{out}},g^{\mathrm{out},+},g^{\mathrm{out},-})$ with full projection certificate (or restart signal).
\begin{enumerate}[leftmargin=1.8em,itemsep=1.5pt]
  \item $\widehat{B}\leftarrow\texttt{ColdMatrix}(p,\mathcal{R})$ \acomment{$\le 2r_{\widehat{B}} m_{\widehat{B}}$ minor queries; Theorem~\ref{co:cold}}
  \item $\Pi\leftarrow\widehat{B}^{\mathsf T}(\widehat{B}\widehat{B}^{\mathsf T})^{-1}\widehat{B}$; \ $P\leftarrow E_+^{\mathsf T}\Pi E_+$ \acomment{orthogonal projection block}
  \item $a_i\leftarrow\max_{q^+\in S_+(p)}q_i^+$, \ $b_i\leftarrow\max_{q^-\in S_-(p)}q_i^-$ \acomment{$2N$ short ellipsoid value LPs}
  \item \textbf{if} mode $=$ leaf: $p\leftarrow p+\Delta p$ via~\eqref{co:jump-formula}; refresh $\widehat{B},\Pi,P\leftarrow\texttt{ColdMatrix}(p,\mathcal{R})$ \acomment{Theorem~\ref{co:confidence}}
  \item Solve paired domain $\mathcal{P}$ via ellipsoid method and scale via~\eqref{co:half-grid} \acomment{Theorem~\ref{co:service8}}
  \item \textbf{for} $\lambda\in I$ in~\eqref{co:remote-scales} \textbf{do}
  \begin{itemize}[leftmargin=1.2em,itemsep=0.5pt]
    \item Build cold matrix at $q_0=p+\lambda z_0$ and update $2N$ shadows $q_0\pm\lambda e_i$ \acomment{cached minors only}
    \item Accept candidates passing $\|w_1(q)-w_1(p)\|_\infty\le 9/32$
  \end{itemize}
  \item Merge original credits with paired and remote candidates via~\eqref{co:hull} \acomment{optional 2-endpoint jump}
  \item Snap to grid $\rho$ and \textbf{return} $(p^{\mathrm{out}},g^{\mathrm{out},+},g^{\mathrm{out},-})$
\end{enumerate}
\end{algfloat}

\subsection{Star-network pricing and payable contraction}
\label{sec:alg-market}

Inside the recursive price search, a return $(x,g)$ achieves strong success at depth $d$ if $L_{\varrho,g}(x)\le t-s_d$. Each $q$-slot rank expert ($q\in\{2,\dots,7\}$) evaluates utilities $u_j=b_j-h p_{i_j}-t$ using a rank-corrected potential
\begin{equation}
  \phi_e(p)=\frac{(1+\kappa)\max_j(u_j)_+-\kappa\sum_j(u_j)_+}{1+(q-1)\kappa},
  \qquad 0<\kappa\le\frac{1}{q-1},
  \label{mh:eq-rank-potential}
\end{equation}
and settles on the negative right directional derivative $g_e(p,x)=-\phi_e'(p;\xi)\in[-1,1]$ along paid rational numerical feedback $\xi_i\approx\tanh((\ln 2)(x_i-p_i)/2)$.

\paragraph{Star-network difference-of-convex pricing.}
To compute a defending price $p^{(t)}$ without solving a high-dimensional exact LP, we compress retained expert wealths by two rounds of directional mass quantization into $M_{\mathrm{rep}}=N^{q+o(1)}$ representatives, split the rounded market potential into a lattice-submodular convex part minus a separable convex part ($\Psi=F-G$), and run a constant number of monotone difference-of-convex steps. Each subproblem reduces to a minimum-cost flow on a star network solved by dense shortest-path augmentations.

\paragraph{Credited list settlement and payable truncated-power refunds.}
Each probe receives a list of odd length $J_*=10^{18}+1$ from its child call and settles on the list-average payoff $\bar{g}_e=J_*^{-1}\sum_{k=1}^{J_*} g_e(p^{(t)},x^{t,k})$. After $r_{q_j}$ probes, endpoints are ranked symmetrically by
\[
  \operatorname{rk}_k=\operatorname{round}_{\mathrm{center}}\!\left(\frac{r_{q_j} J_*+1}{2}+\frac{\theta_{q_j} Y}{G_1}\left(k-\frac{J_*+1}{2}\right)\right)
\]
and polished via Algorithm~\ref{alg:service}. To couple reliability with boundary-complexity shrinkage, dormant and settled returns are paid via a \emph{payable truncated-power refund contract}: for odds $o$, retained multiplier $z\in(0,z_{\max}]$, contraction exponent $\gamma\in(0,1]$, and threshold $M\ge 1$ satisfying $o\ge z_{\max}H(\gamma)/M$ (where $H(\gamma)=\gamma(1-\gamma)^{(1-\gamma)/\gamma}$), the contract pays
\begin{equation}
  \mathsf{R}(z,\mu)=\frac{z}{1+o}\max\bigl\{1,(\mu/M)^\gamma\bigr\}\le \frac{z+o\mu}{1+o}.
  \label{mh:eq-funded-power}
\end{equation}
This contract is strictly affordable from the affine return, maintains a positive cash floor, and makes $\log\mathsf{R}$ strictly $\gamma$-Lipschitz in $\log\mu$.

\subsection{Contracted history and pairwise sources}
\label{sec:alg-history}

Algorithm~\ref{alg:search} coordinates the recursive market over a fixed $201$-band schedule ($j=0,\dots,200$) built from six local policies ($q_j\in\{2,\dots,7\}$), positive rational shares $f_j$ ($\sum_j f_j=1$), sparse root quotas $w_j\ge 0$, and three history modes $\mathrm{mode}_j\in\{\textsf{F},\textsf{W},\textsf{C}\}$.

\begin{algfloat}{Recursive Numerical-Market Price Search (\texttt{PriceSearch})}{alg:search}
\textbf{Input:} Restricted subspace $W$, registry $\mathcal{R}$, $201$-band schedule $\{(q_j,\mathrm{mode}_j,f_j,w_j,\ell_j)\}_{j=0}^{200}$.\\
\textbf{Output:} Side-certifying price $p_{\mathrm{out}}\in\mathbb{Q}^N$ (or restart signal).
\begin{enumerate}[leftmargin=1.8em,itemsep=1.5pt]
  \item Compute phase decoder, range $R$, and depths $D_j=\lceil 2f_j\log N/(\zeta_{q_j}\log\beta_{q_j})\rceil$ \acomment{$\Lambda=N^{4+o(1)}$}
  \item \textbf{Procedure} $\texttt{BandRoot}(j)$:
  \begin{enumerate}[leftmargin=1.5em,itemsep=1pt]
    \item Initialize root wealth according to $\mathrm{mode}_j\in\{\textsf{F},\textsf{W},\textsf{C}\}$ \acomment{fresh, window, or 1D source}
    \item Execute $Q_j^{\mathrm{root}}=N^{w_j+o(1)}$ probes via $\texttt{Node}(j,0)$
    \item \textbf{if} $\mathrm{mode}_j=\textsf{C}$: update 1D sources~\eqref{mh:eq-source-bank}, query views, and $\ell_j$-edge indexes
  \end{enumerate}
  \item \textbf{Procedure} $\texttt{Node}(j,d)$:
  \begin{enumerate}[leftmargin=1.5em,itemsep=1pt]
    \item \textbf{if} $d=D_j$ and $j=200$: compute $p_{\mathrm{base}}$ (Lemma~\ref{mh:lem-terminal}); \textbf{return} $\texttt{StrongService}(p_{\mathrm{base}},0,\mathcal{R},\text{leaf})$
    \item \textbf{if} $d=D_j$ and $j<200$: escrow parent cash; \textbf{return} $\texttt{BandRoot}(j+1)$ \acomment{band cut}
    \item Freeze $\mathrm{ENTRY}$ and set $U\leftarrow 1$ \acomment{unit-refund table}
    \item \textbf{for} $t=1,\dots,r_{q_j}$ \textbf{do}
    \begin{itemize}[leftmargin=1.2em,itemsep=0.5pt]
      \item Compute defending price $p^{(t)}$ via star-network DC flow \acomment{Theorem~\ref{mh:thm-market}}
      \item $\{(x^{t,k},g^{t,k})\}_{k=1}^{J_*}\leftarrow\texttt{Node}(j,d+1)$ \acomment{recursive child call}
      \item $\xi^{t,k}\leftarrow\operatorname{approx\_tanh}((\ln 2)(x^{t,k}-p^{(t)})/2)$ \acomment{paid numerical feedback}
      \item Settle average payoff $\bar{g}_e=J_*^{-1}\sum_k g_e(p^{(t)},x^{t,k})$ via~\eqref{mh:eq-funded-power}; $U\leftarrow U\mathsf{R}$
    \end{itemize}
    \item Rank child endpoints by $\operatorname{rk}_k$; polish list via Algorithm~\ref{alg:service}
    \item Compress $U\to U^-$ along cumulative walls and \textbf{return} polished list
  \end{enumerate}
  \item $x\leftarrow\texttt{BandRoot}(0)$; \ $\sigma_i\leftarrow\operatorname{sgn}(x_i)$; \ \textbf{return} $p_{\mathrm{out},i}=\sigma_i\max\{|x_i|,R+1\}$ \acomment{Proposition~\ref{fw:membership-proposition}}
\end{enumerate}
\end{algfloat}

Within every ordinary subtree of depth $D_j$, Algorithm~\ref{alg:search} applies the contractive refund~\eqref{mh:eq-funded-power} to settled unit refund tables $U$ and compresses $U\to U^-$ by quantizing cumulative wall weights $A_\nu$ along the fixed comparison normals $\mathcal{H}$. Across roots, the three band modes operate as follows:
\begin{itemize}
  \item \emph{Fresh mode ($\textsf{F}$, band $0$):} initializes root wealth from a uniform prior.
  \item \emph{Window mode ($\textsf{W}$, bands $1$--$2$ and $198$--$200$):} carries compressed wall histories across windows of $K$ roots using paid one-sided compression.
  \item \emph{Pairwise source mode ($\textsf{C}$, bands $3$--$197$):} indexing completed roots within a bank by $r=1,2,\dots$ (starting from normalized initial source $W_1=P_0$, $Z_1=1$), each completed root is summarized into one-dimensional exact source accounts $W_r$ over absolute demands ($\mathrm{ABS}$) and pairwise demand differences ($\mathrm{REL}$) across $N^{2+o(1)}$ profiles. Root $r$ invests via an unnormalized spanning-tree prior
  \begin{equation}
    Q_T(\widetilde{P}_r;i,y)=\mathbf{1}_{\mathcal{D}_R}(y)\prod_{u\to v\in T}\widetilde{P}_r\bigl(\mathrm{REL}(h,i_v,i_u,y_v-y_u)\bigr)
    \label{mh:eq-tree-prior}
  \end{equation}
  evaluated on a piecewise-constant lower view $2^{-\varepsilon_{\mathrm{view}}}P_r\le\widetilde{P}_r\le P_r$ kept separate from $W_r$, where the view log-tolerance is set proportional to the band's root probe quota $Q_j^{\mathrm{root}}$:
  \begin{equation}
    \varepsilon_{\mathrm{view}}:=\frac{\delta_{q_j}^0}{4q_j\ln 2}\,Q_j^{\mathrm{root}}=\Theta(Q_j^{\mathrm{root}}),
    \qquad Q_j^{\mathrm{root}}=N^{w_j+o(1)}\ge C_{\mathrm{root}}\log^2 N.
    \label{mh:eq-eps-view}
  \end{equation}
  Upon completion of root $r\ge 1$, adaptive one-sided multiscale kernels $K_r$ ($\sum K_r\le 1$) sized from the pre-update exact density $P_r=W_r/Z_r$ update the exact source via
  \begin{equation}
    W_{r+1}=(1-\delta_r)\bigl[(1-\zeta_r)W_r+\zeta_r Z_r K_r\bigr],
    \qquad \delta_r=\zeta_r=(r+1)^{-2}\quad (r\ge 1).
    \label{mh:eq-source-bank}
  \end{equation}
  Because a connected $\ell_j$-edge left subtree of $T$ touches only $\ell_j+1$ physical coordinates, all $N^{q_j+1}$ expert tuples share $O(N^{\ell_j+1})$ precompiled dominance-sum range indexes.
\end{itemize}
Finally, at the root of Algorithm~\ref{alg:search}, radial outward normalization $p_{\mathrm{out},i}=\sigma_i\max\{|x_i|,R+1\}$ certifies all true coordinate sides $h^*$.

\section{Proof Sketch of Theorem~\ref{intro:thm-main}}
\label{sec:sketch}

This section outlines the proof of Theorem~\ref{intro:thm-main} by stating the core analytical guarantee for each of the four algorithmic layers of Section~\ref{sec:alg} and explaining how they assemble into the $O(nm^2+m^{50})$ bound. Complete proofs of the key connecting steps and the full global accounting appear in Section~\ref{sec:proof-complete}, with technical module proofs in Appendices~\ref{app:co-proofs}--\ref{app:verify}.

\subsection{Reduction equivalence and framework}
\label{sec:sketch-fw}

The outer layer (Section~\ref{sec:col-reduction}) reduces the variable dimension from $n$ to at most $m+1$ without altering any feasibility, optimality, unboundedness, or Farkas condition.

\begin{proposition}[Augmented column-space reduction]
\label{prop:col-reduction}
For any instance of Definition~\ref{def:lp-problem}, exact fraction-free Gaussian elimination on $B=\binom{A}{c^{\mathsf T}}$ finds a column basis $J\subseteq[n]$ of size $|J|=r_B\le m+1$ with $\operatorname{im}(B_J)=\operatorname{im}(B)$ in $O(nm^2)$ exact scalar operations \textup{(}with intermediate rational bit lengths $O(m L_{\mathrm{in}})$ on rational data\textup{)}. Any exact certificate of the reduced program~\eqref{eq:reduced-lp} lifts in $O(n)$ operations to an exact certificate of the same type for~\eqref{intro:lp}.
\end{proposition}

To analyze the reduced core solver on working dimension $N'=\Theta(m)$ under the same accounting lens as \citet{openai2026}, we formalize the discrete class $\mathcal{F}$ of recursive market dissipation algorithms.

\begin{definition}[Recursive market dissipation class $\mathcal{F}$]
\label{fw:rmd}
An instance $(\mathcal{O},\mathcal{L},\mathcal{D})$ belongs to $\mathcal{F}$ if:
\begin{enumerate}[label=\textup{(\roman*)}]
  \item \emph{Calibration access and well-founded recursion:} raw geometry enters solely through paid queries to $\mathcal{O}$, and the logical control flow forms a well-founded tree whose stopping leaves use only $\operatorname{poly}(N)$ port queries and price adjustments relative to their caller's base point.
  \item \emph{Actual capital conservation:} combined available, escrow, reserve, and in-flight cash is nonincreasing under every valid oracle feedback.
  \item \emph{Ordered deficit domination:} analysis deficits $\Delta_v(\theta)$ in a nonnegative ordered cone $\mathcal{X}_+$ satisfy contract-induced aggregation up the tree and extend at the root to all $\theta\in\Theta_0(U)$ with a functional $\Phi_{\mathrm{root}}$ satisfying
  \begin{equation}
    I_{\mathrm{fail}}(\theta,p_{\mathrm{out}})\le \Phi_{\mathrm{root}}(\Delta_{\mathrm{root}}(\theta),z_{\mathrm{root}}),
    \qquad
    \sup_{\theta\in\Theta_0(U)}\Phi_{\mathrm{root}}(\Delta_{\mathrm{root}}(\theta),z_{\mathrm{root}})<1,
    \label{fw:root-all}
  \end{equation}
  where $I_{\mathrm{fail}}(\theta,p)=\mathbf{1}\{\exists\,\Gamma\in\mathcal{C}(U):\max_{s\in\Gamma}(\alpha_s-h p_i)>0\}$.
\end{enumerate}
\end{definition}

Intuitively, Definition~\ref{fw:rmd} turns correctness into an accounting invariant: because $I_{\mathrm{fail}}\in\{0,1\}$, driving $\Phi_{\mathrm{root}}<1$ forces $I_{\mathrm{fail}}(\theta^*,p_{\mathrm{out}})=0$ at the true hidden state $\theta^*$, certifying every coordinate side $h^*$. Because market analysis directly dominates only hidden states $\theta\in\Theta_\tau$ consistent with the observed transcript $\tau$, the radial output push in Step~4 of Algorithm~\ref{alg:search} extends~\eqref{fw:root-all} to all of $\Theta_0(U)$.

\begin{proposition}[Radial root extension and unified membership]
\label{fw:membership-proposition}
If a completed restart-free run returns $x$ satisfying $I_{\mathrm{fail}}(\theta,x)\le \Phi_0(\delta(\theta),z_{\mathrm{root}})\le q_N<1$ for all consistent $\theta\in\Theta_\tau$, then outputting
\begin{equation}
  p_{\mathrm{out},i}=\sigma_i\max\{|x_i|,R+1\},
  \qquad \sigma_i=\begin{cases}+1, & x_i\ge 0,\\ -1, & x_i<0,\end{cases}
  \label{fw:radial-output}
\end{equation}
closes~\eqref{fw:root-all} over all $\theta\in\Theta_0(U)$ in $N^{5+o(1)}$ bit operations and preserves all signed coordinate credits once $\sigma_i=h^*(i)$. Under this normalization, both \textup{\citet{openai2026}} and Algorithms~\ref{alg:service}--\ref{alg:search} belong to $\mathcal{F}$.
\end{proposition}

\subsection{Calibration and numerical services}
\label{sec:sketch-cal}

Polynomial counting \citep[Section~5]{openai2026} caps the size of any dissociated minor set at
\begin{equation}
  |I|<D_{\mathrm{cal}}=O(N^2\log N).
  \label{co:dissociation}
\end{equation}
Because Algorithm~\ref{alg:top} shares one calibration registry $\mathcal{R}$ across all $O(N)$ Schur-complement coordinate restrictions, at most $O(N+D_{\mathrm{cal}})=N^{2+o(1)}$ total price-search attempts occur globally.

Within each restart-free phase, the main bottleneck in \citet{openai2026} is that iterative raw-minor pivoting requires $\operatorname{poly}(N)$ internal bits and blows up the demand bit length to $\Theta(N^{27})$. Our divide-and-conquer frame orthogonalization replaces this with $O(\log^2 N)$ internal precision.

\begin{theorem}[Balanced cold matrix and initialization cost]
\label{co:cold}
For a raw full-row-rank $r_{\widehat{B}}\times m_{\widehat{B}}$ matrix with $r_{\widehat{B}},m_{\widehat{B}}=O(N)$ at any queried price, at most $2r_{\widehat{B}}m_{\widehat{B}}$ minor requests construct a short rational row basis $\widehat{B}$ with an exact identity column block, basic coefficients strictly below $2$, and all single-swap minors cached. Under a common reciprocal scaling, its orthogonal projection $\Pi$ lies within any prescribed $N^{-K_0}$ of the true projection. Internal precision $E=O(\log^2 N)$ suffices, yielding
\begin{equation}
  T_{\mathrm{cold}}=N^{8+o(1)},
  \qquad
  \Lambda=N^{4+o(1)},
  \qquad
  T_{\mathrm{init}}=N^{28+o(1)}.
  \label{co:cold-bounds}
\end{equation}
\end{theorem}

The key intuition (proof in Appendix~\ref{app:co-cold}) is that numerical maximum-volume column selection keeps the smallest singular value of every stacked frame at least $\Omega(1/N)$, so Gram--Schmidt error amplifies by only $O(N)$ across $\lceil\log_2 r_{\widehat{B}}\rceil$ recursion levels; $E=O(\log^2 N)$ bits therefore suffice and immediately cut $\Lambda$ to $N^{4+o(1)}$.

Next, by symmetry of the positive projection block $P=E_+^{\mathsf T}\Pi E_+$, any pair $q^+\in S_+(p)$ and $q^-\in S_-(p)$ in~\eqref{co:robust-sets} is nearly orthogonal:
\begin{equation}
  0\le (q^+)^{\mathsf T}q^-=((I-P)q^+)^{\mathsf T}q^-+(q^+)^{\mathsf T}Pq^-\le 2\varepsilon_{\mathrm{ora}}.
  \label{co:cross-orthogonality}
\end{equation}
Hence the coordinate caps satisfy $a_i b_i\le 2\varepsilon_{\mathrm{ora}}$ on every coordinate simultaneously, yielding a one-shot $O(\log N)$ potential drop across all primal and dual circuits at once.

\begin{theorem}[One-shot confidence jump from robust caps]
\label{co:confidence}
When $S_+(p)$ and $S_-(p)$ are nonempty, computing $\Delta p_i$ via~\eqref{co:jump-formula} by binary comparisons gives $\|\Delta p\|_\infty=O(\log N)$ and simultaneously drops the Gibbs potential of every true circuit $\Gamma$ by
\begin{equation}
  \Psi_\Gamma(p+\Delta p)\le \Psi_\Gamma(p)-H_K,
  \qquad H_K=\log_2\frac{1}{2N\sqrt{2\varepsilon_{\mathrm{ora}}}}\ge (K/2-1)L_N-\frac{3}{2}.
  \label{co:confidence-gain}
\end{equation}
\end{theorem}

Combining the balanced cold matrix (Theorem~\ref{co:cold}), coordinate caps and leaf confidence jump (Theorem~\ref{co:confidence}), ellipsoid paired-domain optimization, cached remote shadow pivoting, and signed credit merging keeps the entire numerical service within the same $N^{8+o(1)}$ budget.

\begin{theorem}[Complete strong numerical service]
\label{co:service8}
Within a restart-free calibration phase, every internal and physical-leaf call to Algorithm~\ref{alg:service} runs in $N^{8+o(1)}$ total operations and outputs polished signed credits satisfying~\eqref{co:hull} with height $\Lambda=N^{4+o(1)}$.
\end{theorem}

\subsection{Market contraction and history bounds}
\label{sec:sketch-mh}

At each internal node of Algorithm~\ref{alg:search}, numerical feedback and payable truncated-power contracts simultaneously accelerate pricing and contract both failure deficits and boundary sensitivity.

\begin{theorem}[Pricing, deficit contraction, and persistent rate]
\label{mh:thm-market}
Let $q\in\{2,\dots,7\}$ be a verified local policy \textup{(}Appendix~\ref{app:verify}\textup{)} with odd list length $J_*=10^{18}+1$, branching factor $r_q$, transfer constant $C_q$, and conversion exponent $\theta_q$.
\begin{enumerate}[label=\textup{(\roman*)}]
  \item \emph{Star-network pricing:} given nonnegative retained wealths $w_e$, one can deterministically compute a price $p$ in $N^{q+2+o(1)}$ operations beyond history queries such that $\sum_e w_e g_e(p,\xi)\le\delta_m\sum_e w_e$ \textup{(}$\delta_m=2^{-48}$\textup{)} for every bounded rational direction $\xi$.
  \item \emph{Deficit contraction:} settling on list-average payoffs $\bar{g}_e=J_*^{-1}\sum_{k=1}^{J_*} g_e(p,x^k)$, ranking child endpoints symmetrically by $\operatorname{rk}_k$, and polishing via Algorithm~\ref{alg:service} guarantees that the list deficit $\Delta=(Y z^{\mathrm{fail}}-\Omega)_+$ contracts across ordinary nodes:
  \begin{equation}
    \Delta_{\mathrm{parent}}\le (\theta_q C_q)^{-1}\sum_{t=1}^{r_q}\mathbb{E}\Delta_t.
    \label{mh:eq-deficit-contraction}
  \end{equation}
  \item \emph{Persistent contraction:} switching dormant tiers beyond horizon $H_{\mathrm{tail}}=256$ to~\eqref{mh:eq-funded-power} yields a persistent log-refund Lipschitz factor
  \begin{equation}
    \gamma_*=\max\left\{\frac{D_q}{\theta_q C_q},\,\frac{v_{\mathrm{tail}} D_{q+1}}{\theta_q C_q}\right\}<\frac{3}{4}.
    \label{mh:eq-persistent-contraction}
  \end{equation}
\end{enumerate}
\end{theorem}

The persistent contraction $\gamma_*<3/4$ decouples a subtree's probe count $P=r_q^D$ from its retained wall variation $V=\max\{1,(r_q\gamma_*)^D\}$. Coupled with exact $1$D source updates~\eqref{mh:eq-source-bank}, separate query views $\widetilde{P}_r$ at log-tolerance $\varepsilon_{\mathrm{view}}=\Theta(Q^{\mathrm{root}})$, and shared $\ell$-edge left subtrees, this bounds all history and index work far below the $P^q$ barrier.

\begin{theorem}[Contracted history and pairwise source transfer]
\label{mh:thm-history}
Fix a policy $q\in\{2,\dots,7\}$, subtree depth $D=O(\log N)$, $P=r_q^D$, $V=\max\{1,(r_q\gamma_*)^D\}$, root probe quota $Q^{\mathrm{root}}\ge C_{\mathrm{root}}\log^2 N$, and view log-tolerance $\varepsilon_{\mathrm{view}}$ from~\eqref{mh:eq-eps-view}.
\begin{enumerate}[label=\textup{(\roman*)}]
  \item \emph{Window history cost:} a $K$-root window in mode~$\textsf{W}$ with $Q^{\mathrm{root}}$ probes per root and total compression budget $\Lambda\ge 1$ incurs history work
  \[
    N^{o(1)}K Q^{\mathrm{root}} P V^{q-1}\max\!\left\{1,\frac{K Q^{\mathrm{root}}}{\Lambda}\right\}^{q-1}.
  \]
  \item \emph{Pairwise refund, view capacity, and root absorption:} in mode~$\textsf{C}$, updating~\eqref{mh:eq-source-bank} for completed roots $r\ge 1$ with adaptive kernels over retained walls certifies, for every completed root satisfying $\sum_e Q(\widetilde{P}_r)(e)\mu_r(e)\le 1$,
  \begin{equation}
    \log_2^+\mu_r(y)\le 2q\varepsilon_{\mathrm{view}}+O_q(\log N+\log(r+2))+2\sum_{e\in E(y)}\log_2^+\rho_r(e),
    \label{mh:eq-source-refund}
  \end{equation}
  where $\rho_r(e)=W_{r+1}(e)/W_r(e)$ satisfies $\sum_{r\ge 1}\log_2^+\rho_r(e)=O(\Lambda)$. The piecewise-constant lower view $2^{-\varepsilon_{\mathrm{view}}}P_r\le\widetilde{P}_r\le P_r$ maintains capacity $K_{\mathrm{view},r}=\widetilde{O}(1+\Lambda/Q^{\mathrm{root}}+rV)$ with per-root appends $M_{\mathrm{app}}=\widetilde{O}(V\max\{1,\Lambda/Q^{\mathrm{root}}\})$, and the $2q\varepsilon_{\mathrm{view}}$ term in~\eqref{mh:eq-source-refund} is absorbed by half of the root's own $Q^{\mathrm{root}}$ probe margin.
  \item \emph{Shared left-subtree indexes:} using an $\ell$-edge connected left subtree, a $k$-root mode-$\textsf{C}$ window incurs index cost $N^{\ell+1+o(1)}(K_{\mathrm{view},1}^\ell+k M_{\mathrm{app}} K_{\mathrm{view}}^{\ell-1})$ and history query cost $N^{q+1+o(1)}k Q^{\mathrm{root}} P V^{q-1} K_{\mathrm{view}}^{q-\ell}$.
\end{enumerate}
\end{theorem}

\subsection{Global schedule closure}
\label{sec:sketch-global}

Stepping $q_j$ down from $7$ to $2$ across $201$ bands balances tree depth against history width: high-$q$ policies shrink depth cheaply near the root while history is small, and lower-$q$ policies keep mode-$\textsf{C}$ history and index exponents below $50$ near the bottom.

\begin{theorem}[Core $O(N^{50})$ total operation bound]
\label{mh:thm-total}
Instantiated with the six local policies and $201$-band schedule of Appendix~\ref{app:verify}, Algorithms~\ref{alg:service}--\ref{alg:search} satisfy all local, window-absorption \textup{(}$\max_j\tau_j\le -10^{-5}$\textup{)}, and terminal gates, with search-tree exponent $S_{201}<39.96$ and maximum cost exponent
\begin{equation}
  E_{\mathrm{tot}}=\max\left\{28,\;10+S_{201},\;\max_{0\le j\le 200}\max\mathfrak{E}_j\right\}<49.98<50-\frac{1}{100}.
  \label{mh:eq-total-exact}
\end{equation}
Consequently, the core solver runs in $T_{\mathrm{core}}(N)=O(N^{50})$ total operations and traverses $O(N^{36}\log(NR+1))=O(N^{40})$ search-tree nodes per search.
\end{theorem}

Putting the four pieces together sketches Theorem~\ref{intro:thm-main}: Proposition~\ref{prop:col-reduction} compresses the input to dimension $N'=O(m)$ in $O(nm^2)$ operations; Theorems~\ref{co:cold}--\ref{mh:thm-total} solve the reduced LP in $T_{\mathrm{core}}(N')=O(m^{50})$ operations with search-tree size $O(m^{40})$ and polynomial bit heights; and Proposition~\ref{prop:col-reduction} lifts the exact certificate back to $\mathbb{R}^n$ in $O(n)$ operations.

\section{Exact Accounting and Proof of Theorem~\ref{intro:thm-main}}
\label{sec:proof-complete}

We now turn the roadmap of Section~\ref{sec:sketch} into a closed proof. Beyond the sketch above, this section establishes the exact certificate-lifting proof of Proposition~\ref{prop:col-reduction} (Section~\ref{sec:proof-col}), proves the one-shot confidence jump and service budget accounting for Theorems~\ref{co:confidence} and~\ref{co:service8} (Section~\ref{sec:proof-cal}), and derives the explicit schedule prefix recurrences, anchor transport exponents, and band cost ledger needed to close Theorem~\ref{intro:thm-main} (Section~\ref{sec:proof-main}).

\subsection{Proof of Proposition~\ref{prop:col-reduction}}
\label{sec:proof-col}

\begin{proof}[Proof of Proposition~\ref{prop:col-reduction}]
Apply exact fraction-free (Bareiss) Gaussian elimination across the $n$ columns of $B=\binom{A}{c^{\mathsf T}}$, selecting at most $r_B\le m+1$ pivot columns. Each elimination step updates $O(m)$ rows, taking $O(nm^2)$ exact scalar operations. On rational inputs, after clearing column denominators, every intermediate Bareiss entry is an exact subdeterminant of $B$ of bit length $O(m L_{\mathrm{in}})$.

Let $J\subseteq[n]$ be the pivot column set. Since $\operatorname{im}(B_J)=\operatorname{im}(B)$, every column of $B$ is a linear combination of the columns of $B_J$; restricting to the top $m$ rows gives $\operatorname{im}(A_J)=\operatorname{im}(A)$ and $\operatorname{rank}(A_J)=\operatorname{rank}(A)$. Each certificate of Definition~\ref{def:lp-problem} lifts in $O(n)$ copy operations:
\begin{enumerate}[label=\textup{(\roman*)}]
  \item \emph{Finite optimum:} given a strictly complementary pair $(z,y)$ for~\eqref{eq:reduced-lp}, set $x_J=z$, $x_{J^c}=0$, and retain $y$. Then $s=b-Ax=b-A_Jz\ge 0$, $s^{\mathsf T}y=0$, and $s+y>0$. Moreover, $B_J^{\mathsf T}\binom{y}{-1}=0$ implies $B^{\mathsf T}\binom{y}{-1}=0$ because $\operatorname{im}(B_J)=\operatorname{im}(B)$, yielding $A^{\mathsf T}y=c$.
  \item \emph{Unbounded objective:} zero-padding feasible $z$ and improving ray $r_J$ on $J^c$ gives $x,r_{\mathrm{ray}}\in\mathbb{R}^n$ with $Ax=A_Jz\le b$, $Ar_{\mathrm{ray}}=A_Jr_J\le 0$, and $c^{\mathsf T}r_{\mathrm{ray}}=c_J^{\mathsf T}r_J>0$.
  \item \emph{Infeasibility:} retaining $y\ge 0$ directly yields $A^{\mathsf T}y=0$ (from $\operatorname{im}(A_J)=\operatorname{im}(A)$), $b^{\mathsf T}y<0$, and $|\operatorname{supp} y|\le 1+\operatorname{rank}(A_J)=1+\operatorname{rank}(A)$.
\end{enumerate}
\end{proof}

\subsection{Proof of Theorem~\ref{co:confidence} and service accounting}
\label{sec:proof-cal}

\begin{proof}[Proof of Theorem~\ref{co:confidence}]
Evaluating the near-orthogonality bound~\eqref{co:cross-orthogonality} on coordinatewise maximizers gives $a_i b_i\le 2\varepsilon_{\mathrm{ora}}$, and flooring at $\varepsilon_{\mathrm{ora}}$ preserves $\widehat{a}_i\widehat{b}_i\le 2\varepsilon_{\mathrm{ora}}$. Because $\pi_{\Gamma,i}(p)\le a_i$ for every primal circuit and $\pi_{\Gamma,i}(p)\le b_i$ for every dual circuit, exact change of measure in~\eqref{eq:prelim-gibbs} yields on both sides
\[
  \sum_i \pi_{\Gamma,i}(p)2^{-h\Delta p_i}
  \le 2\sum_i\sqrt{\widehat{a}_i\widehat{b}_i}
  \le 2N\sqrt{2\varepsilon_{\mathrm{ora}}}.
\]
Taking base-$2$ logarithms gives~\eqref{co:confidence-gain}. If either $S_+(p)$ or $S_-(p)$ is empty, a uniform shift achieves any prescribed drop.
\end{proof}

At a physical leaf where the geometric base event guarantees $\max_{i\in\Gamma}(a_i-hp_i)\le t_{\mathrm{leaf}}$, rounding $a_i=\lfloor\alpha_i\rfloor$ yields $\Psi_\Gamma(p)<t_{\mathrm{leaf}}+1+\log_2(2N)$. Because the total tree depth is $O(\log N)$, the leaf slack schedule obeys $s_{\mathrm{leaf}}+4+\log_2(2N)\le C_B L_N$ for a fixed constant $C_B$. Fixing $K=2\lceil C_B\rceil+8$ gives $H_K\ge (K/2-1)L_N-3/2\ge s_{\mathrm{leaf}}+4+\log_2(2N)$, so Theorem~\ref{co:confidence} rigorously drops $\Psi_\Gamma(p+\Delta p)\le t_{\mathrm{leaf}}-s_{\mathrm{leaf}}-3$, securing three units of reserve before refreshing $\widehat{B},\Pi,P$ and running paired-control, remote-shadow, and credit-merging polishing to preserve~\eqref{co:hull}. Summing the module costs established in Appendix~\ref{app:co-proofs}---$N^{8+o(1)}$ for cold matrices (Theorem~\ref{co:cold}), $N^{8+o(1)}$ for the paired-domain ellipsoid solve, $N^{8+o(1)}$ across the $O(\log N)$ remote scales, $N^{6+o(1)}$ for coordinate caps (Proposition~\ref{co:caps}) and the optional two-endpoint jump (Theorem~\ref{co:joint}), and $N^{5+o(1)}$ for cached shadows and grid rounding---closes Theorem~\ref{co:service8}.

\subsection{Schedule exponents and proof of Theorem~\ref{intro:thm-main}}
\label{sec:proof-main}

Let the $201$-band schedule ($j=0,\dots,200$) specify policies $q_j\in\{2,\dots,7\}$, positive rational shares $f_j$ ($\sum_j f_j=1$), sparse root quotas $w_j\ge 0$, and directed local rates $g_q,c_q,v_q,u_{q,3},u_{7,8}$ (Appendix~\ref{app:verify}). Starting from $S_0=C_0^{\mathrm{pre}}=U_0=0$, the probe share $x_j=g_{q_j}f_j$, wall-variation share $\nu_j=v_{q_j}f_j$, and cumulative prefixes satisfy
\begin{equation}
  S_{j+1}=S_j+x_j+w_j,
  \qquad
  C_{j+1}^{\mathrm{pre}}=C_j^{\mathrm{pre}}+c_{q_j}f_j+w_j,
  \qquad
  U_{j+1}=U_j+u_{q_j,3}f_j.
  \label{mh:eq-prefixes}
\end{equation}
For any candidate anchor $0\le a<j$ preceding a non-fresh band $j$, the anchor-to-band moment transport exponent is
\begin{equation}
  \rho_j(a)=
  \begin{cases}
    2\min\{1,\,U_j-U_a\}, & \mathrm{mode}_j=\textsf{C},\\
    8\min\bigl\{1,\,u_{7,8}\sum_{a\le k<j}f_k\bigr\}, & \mathrm{mode}_j=\textsf{W},\ q_j=7,\\
    3\min\{1,\,U_j-U_a\}, & \mathrm{mode}_j=\textsf{W},\ q_j=2,
  \end{cases}
  \label{mh:eq-rho}
\end{equation}
reflecting $2$-slot physical edges in mode~$\textsf{C}$ (via H\"older's bound $D_2\le D_3^{2/3}$) and $(q_j+1)$-slot tuples in mode~$\textsf{W}$. Each non-fresh band selects the latest anchor $a_j<j$ whose window absorption margin obeys
\begin{equation}
  \tau_j=4+\rho_j(a_j)-w_j-(C_j^{\mathrm{pre}}-C_{a_j}^{\mathrm{pre}})\le -10^{-5}.
  \label{mh:eq-tau}
\end{equation}
Lemma~\ref{app:anchor-existence} (Appendix~\ref{app:verify}) verifies that $a=0$ is always feasible, guaranteeing $\tau_j\le -10^{-5}$ for every $j\ge 1$. Under a frozen anchor reference measure, Lemma~\ref{mh:lem-window-absorption} (Appendix~\ref{app:mh-window}) absorbs all window log-budgets into ancestor failure indicators, while Lemma~\ref{mh:lem-terminal} balances ancestor weights $W_j=b_{0j}/a_{0j}$ at terminal leaves to bound $\Pr(E_{\mathrm{geom}})\le (4N^2)^{L/2}\prod_j(a_{0j}b_{0j})^{D_j/2}$ ($L=160$).

Introducing the band-level exponents
\begin{align*}
  \Theta_j&=\max\{0,\tau_j+S_j-S_{a_j}\}, &
  H_j^0&=q_j+3+S_j+x_j+w_j+(q_j-1)\nu_j,\\
  \beta_j^{\mathrm{view}}&=\max\{0,4-w_j,\Theta_j+\nu_j\}, &
  a_j^{\mathrm{app}}&=\nu_j+(4-w_j)_+,
\end{align*}
and including the top-level $N^2$ factor for restarts and support recovery, the headline cost exponents across band $j$ are
\begin{equation}
\begin{aligned}
  \mathcal{E}_j^{\mathrm{hist},\textsf{C}}&=H_j^0+(q_j-\ell_j)\beta_j^{\mathrm{view}}, &
  \mathcal{E}_j^{\mathrm{idx}}&=\ell_j+3+S_j+a_j^{\mathrm{app}}+(\ell_j-1)\beta_j^{\mathrm{view}},\\
  \mathcal{E}_j^{\mathrm{svc}}&=10+S_j+x_j+w_j, &
  \mathcal{E}^{\mathrm{leaf}}&=10+S_{201},\qquad \mathcal{E}^{\mathrm{init}}=28,
\end{aligned}
\label{mh:eq-headline-exponents}
\end{equation}
with all remaining auxiliary families recorded in Appendix~\ref{app:full-ledger}. Exact integer evaluation (Proposition~\ref{app:verified-all}, Appendix~\ref{app:verify}) certifies $S_{201}<39.96$ and $E_{\mathrm{tot}}<49.98<50-1/100$, closing Theorem~\ref{mh:thm-total}.

\begin{proof}[Proof of Theorem~\ref{intro:thm-main}]
Given an instance of Definition~\ref{def:lp-problem} with $m\ge 1$ constraints and $n$ variables, Algorithm~\ref{alg:top} first applies Proposition~\ref{prop:col-reduction} to $B=\binom{A}{c^{\mathsf T}}$ in $O(nm^2)$ exact scalar operations (with intermediate rational bit lengths $O(m L_{\mathrm{in}})$), extracting a column basis $J$ of size $r_B\le m+1$ and forming the reduced program~\eqref{eq:reduced-lp} of homogenized working dimension $N'=\max\{\Theta(m),N_*\}=O(m)$.

Within each completed restart-free phase of Algorithm~\ref{alg:search} on dimension $N'$, the common all-minor calibration extension fixes unrounded demands for all true circuits, and Theorem~\ref{co:service8} guarantees that every strong numerical service preserves~\eqref{co:hull}. Actual capital conservation (Lemma~\ref{fw:rounding} and Theorem~\ref{mh:thm-market}), deficit contraction~\eqref{mh:eq-deficit-contraction}, pairwise source transfer (Theorem~\ref{mh:thm-history}), window absorption (Lemma~\ref{mh:lem-window-absorption}), and the terminal negative-moment leaf bound (Lemma~\ref{mh:lem-terminal}) drive the root failure indicator $F_1\in\{0,1\}$ strictly below $1$, hence $F_1=0$. Proposition~\ref{fw:membership-proposition} extends root domination to $\Theta_0(U)$ and recovers all true coordinate sides $h^*$.

Across all $O(N')$ Schur-complement support restrictions sharing one calibration registry $\mathcal{R}$,~\eqref{co:dissociation} caps global restarts at $O(D_{\mathrm{cal}})=N'^{2+o(1)}$, yielding $O(N'+D_{\mathrm{cal}})=N'^{2+o(1)}$ total search attempts. Theorem~\ref{mh:thm-total} (closed by Proposition~\ref{app:verified-all}) bounds all core work by $T_{\mathrm{core}}(N')=O(N'^{50})=O(m^{50})$ with search-tree size $O(m^{36}\log(mR+1))=O(m^{40})$, generated control heights $\operatorname{poly}(m)$, and rational intermediate heights $\operatorname{poly}(m,n,L_{\mathrm{in}})$. Finally, Proposition~\ref{prop:col-reduction} lifts the exact certificate back to $\mathbb{R}^n$ in $O(n)$ operations, establishing $T_{\mathrm{tot}}(m,n)=O(nm^2+m^{50})$.
\end{proof}

\subsection*{Code and Data Availability}

The standalone exact-arithmetic verification code certifying all six local policies ($q=2,\dots,7$), the $201$-band schedule, and every cost-ledger margin reported in this paper uses only the Python standard library and is publicly available at \url{https://github.com/Xbow-Git/strongly-polynomial-lp-m50}.

\clearpage
\appendix

\section{Complexity of \texorpdfstring{\citet{openai2026}}{OpenAI (2026)}}
\label{oa:complete}

This appendix expands the deterministic operation count of \citet[Sections~3--6]{openai2026} into an explicit polynomial in $N=\Theta(m+n)$, using standard incremental cell refinement, classical integer arithmetic, LLL basis reduction, and the rational-factor ellipsoid method. We first bound the search-tree size and demand bit length (Appendix~\ref{oa:complete-tree}), and then sum the pricing and calibration costs across all restarts (Appendix~\ref{oa:complete-cells}).

\subsection{Search tree and demand height}
\label{oa:complete-tree}

The recursive price search of \citet{openai2026} fixes the branching factor $r$, tree exponent $\rho_{\mathrm{OA}}$, and tree depth $d_{\mathrm{tree}}$ by
\begin{equation}
  r=2^{19}+1,\qquad
  \rho_{\mathrm{OA}}=\frac{\log r}{\log(5/4)},\qquad
  d_{\mathrm{tree}}=\min\bigl\{d\ge 1 : d\text{ odd},\; (5/4)^d>2N\bigr\}.
  \label{oa:complete-tree-parameters}
\end{equation}
Non-root internal nodes perform $r$ probes, while the root performs $r_0$ probes scaled to the size of the expert set $\mathcal{E}$. Each expert selects four ordered slots and an optional level pivot from $a=2N(2R+1)$ choices, so
\[
  |\mathcal{E}|=a^4(1+d_{\mathrm{tree}}a),
  \qquad
  r_0=r+3072\lceil\log_2(|\mathcal{E}|+1)\rceil=\Theta(\log(NR+1)).
\]
Summing probes across the recursion tree, one uninterrupted search executes
\begin{equation}
  \mathsf{P}(N,R)=r_0\sum_{j=0}^{d_{\mathrm{tree}}-1} r^j=\Theta\!\left(N^{\rho_{\mathrm{OA}}}\log(NR+1)\right)
  \label{oa:complete-one-run}
\end{equation}
physical label queries, matching the $O(N^{60}\log(NR+1))$ bound reported in \citet[Section~6.6]{openai2026}.

To determine the demand range $R$, we follow Sections~3.2, 4.3, and~5.2--5.4 of \citet{openai2026}. Accuracy $10000 N^2$ sets the linear-type parameter and dissociated-set cap to
\[
  K=\Theta(N^3),
  \qquad
  D_{\mathrm{sep}}=(2N+1)^6=\Theta(N^6),
\]
and chooses $\eta^{-1}$ as the smallest power of two at least $4D_{\mathrm{sep}}2^K$. The recursive compression bounds for $0\le p\le s<D_{\mathrm{sep}}$ are defined sequentially by
\begin{align}
  A_{\mathrm{ext}}&=2^K(D_{\mathrm{sep}}+4)/\eta, &
  M&=(D_{\mathrm{sep}}+1)A_{\mathrm{ext}}^{D_{\mathrm{sep}}+1},\notag\\
  \epsilon_s^{-1}&=100(s+1)M, &
  C_s&=2^{s(s+1)}(2/\epsilon_s)^{s+1},\notag\\
  H_s&=100 M C_s, &
  B_s&=10 M(s H_s+3),\notag\\
  U_{s,p}&=B_s^{p+2}/\eta. & &
  \label{oa:complete-compression-parameters}
\end{align}
These yield the demand range $R=4F$, where
\[
  F=\max_{0\le p\le s<D_{\mathrm{sep}}}(D_{\mathrm{sep}}+2)(A_{\mathrm{ext}}U_{s,p}+1)^{D_{\mathrm{sep}}+1}\frac{U_{s,p}}{\eta}.
\]
Taking logarithms at each step of~\eqref{oa:complete-compression-parameters} gives the height progression
\begin{equation}
\begin{aligned}
  \log M&=\Theta(N^9), &
  \max_s\log C_s&=\Theta(N^{15}),\\
  \max_{s,p}\log U_{s,p}&=\Theta(N^{21}), &
  b_0:=\lceil\log_2(R+1)\rceil&=\Theta(N^{27}).
\end{aligned}
  \label{oa:complete-heights}
\end{equation}
Substituting $b_0=\Theta(N^{27})$ into~\eqref{oa:complete-one-run}, a single search tree uses
\begin{equation}
  \mathsf{P}=O(N^{\rho_{\mathrm{OA}}+27}),
  \qquad
  b_0=O(\mathsf{P}).
  \label{oa:complete-P}
\end{equation}

\subsection{Cells, pricing, and calibration}
\label{oa:complete-cells}

We next bound the work performed inside each search probe and across all calibration restarts. Grouping experts by non-demand attributes yields $O(N^5\log N)$ groups, each parameterized by at most five integer guesses along $15$ comparison directions (five coordinates and ten pairwise differences). Every query introduces $O(1)$ hyperplanes per group, giving $O(\mathsf{P})$ hyperplanes per group over a run and
\begin{equation}
  G=\widetilde{O}(N^5 \mathsf{P}^5)
  \label{oa:complete-cell-count}
\end{equation}
total arrangement cells. Maintaining a single common power-of-two wealth denominator bounds the bit length of all wealths and separation halfspaces by
\[
  L_{\mathrm{mkt}}=O(\mathsf{P}+b_0+\log N)=O(\mathsf{P}).
\]
Evaluating the market separator across $O(G)$ cells with $B$-bit registers therefore costs $\widetilde{O}(GB^2)$ bit operations.

To solve each exact market pricing LP in $d_{\mathrm{var}}=O(N)$ variables, note that Hadamard's bound caps the vertex height of any integer inequality system of bit length $L$ at $H=O(d_{\mathrm{var}}(L+\log d_{\mathrm{var}}))$. Applying the rational-factor ellipsoid method (Lemma~\ref{co:value}) takes $\widetilde{O}(N^3 L)$ separation calls at working register height $B_{\mathrm{ell}}=\widetilde{O}(N^3 L)$. Because optimal market vertices are half-integers of magnitude $O(d_{\mathrm{tree}}NR)$, computing the optimal height and minimizing all $N$ coordinates lexicographically invokes the separator $\widetilde{O}(N^4 L_{\mathrm{mkt}})$ times. Hence each pricing probe costs
\begin{equation}
  T_{\mathrm{price}}
  \le \widetilde{O}\!\left(N^4 L_{\mathrm{mkt}}(G+N^2)(N^3 L_{\mathrm{mkt}})^2\right)
  \le \widetilde{O}(N^{15}\mathsf{P}^8),
  \label{oa:complete-one-price}
\end{equation}
and summing over $\mathsf{P}$ probes gives a single-run market cost of $T_{\mathrm{market,run}}\le \widetilde{O}(N^{15}\mathsf{P}^9)$.

For calibration, let $s<D_{\mathrm{sep}}=O(N^6)$ be the number of active seeds, with lattice-input height $h_{\mathrm{lat}}=O(N^{15})$ and linear-form height $h_{\mathrm{lin}}=O(s\log C_s)=O(N^{21})$. Evaluating one sign query across up to $s+1$ minors ($O(N^4)$ scalar operations per minor) and extracting $s$ digits across $O(N^2)$ minors yields
\[
  T_{\mathrm{sign}}\le \widetilde{O}\bigl((s+1)(N^4+h_{\mathrm{lin}}^2)\bigr)=\widetilde{O}(N^{48}),
  \qquad
  T_{\mathrm{basis}}\le \widetilde{O}\bigl(N^2(s+1)h_{\mathrm{lat}}T_{\mathrm{sign}}\bigr)=\widetilde{O}(N^{71}).
\]
Each scale rebuild invokes classical LLL \citep{lll1982} up to $s$ times at $O(k^6 h^3)$ bit operations per call, costing
\[
  T_{\mathrm{rebuild}}=O(s^7 h_{\mathrm{lat}}^3)=O(N^{87}),
\]
while short coordinate label LPs cost $N^{19+o(1)}$. Across $O(N^6)$ restarts per side decision, $O(N)$ coordinate restrictions, and $O(1)$ outer feasibility calls, the global run count is $O(N^7)$.

\begin{proposition}[Total complexity of OpenAI's deterministic implementation]
\label{oa:complete-bound}
Under the subroutines above, the total operation count and cumulative label query count of \textup{\citet{openai2026}} satisfy
\begin{align}
  T_{\mathrm{OA}}(N)&\le N^{7+o(1)}\bigl(N^{15}\mathsf{P}^9+\mathsf{P}N^{71}+N^{87}\bigr)
  \le N^{265+9\rho_{\mathrm{OA}}+o(1)}=O(N^{797}),\label{oa:complete-total-bound}\\
  Q_{\mathrm{OA,tot}}(N)&\le N^{7+o(1)}\mathsf{P}\le N^{34+\rho_{\mathrm{OA}}+o(1)}=O(N^{94}).\label{oa:complete-total-queries}
\end{align}
\end{proposition}

\begin{proof}
Substituting~\eqref{oa:complete-P} into~\eqref{oa:complete-total-bound}--\eqref{oa:complete-total-queries} gives the exponents $265+9\rho_{\mathrm{OA}}$, $105+\rho_{\mathrm{OA}}$, and $94$. Evaluating the Taylor series
\[
  2\sum_{j=0}^5 \frac{z^{2j+1}}{2j+1}
  <\log\frac{1+z}{1-z}
  <2\sum_{j=0}^5 \frac{z^{2j+1}}{2j+1}+\frac{2z^{13}}{13(1-z^2)}
\]
at $z=1/3$ and $z=1/9$ gives $\log 2<693148/10^6$ and $\log(5/4)>223143/10^6$. Combined with $\log(1+2^{-19})<2^{-19}$, we obtain
\[
  \rho_{\mathrm{OA}}<\frac{19\cdot(693148/10^6)+2^{-19}}{223143/10^6}<59.02,
\]
so $265+9\rho_{\mathrm{OA}}<796.18<797$ and $34+\rho_{\mathrm{OA}}<93.02<94$.
\end{proof}

\section{Proofs for Calibration and Services}
\label{app:co-proofs}

This appendix establishes the calibration compression bounds and numerical service guarantees of Sections~\ref{sec:alg-oracle} and~\ref{sec:sketch-cal}. We cover integer height and rectangular compression (Appendix~\ref{app:co-comp}), the proof of Theorem~\ref{co:cold} (Appendix~\ref{app:co-cold}), the rational-factor ellipsoid solver and two-endpoint credit jump (Appendix~\ref{app:co-ellipsoid}), and the proof of Theorem~\ref{co:service8} (Appendix~\ref{app:co-service}).

\subsection{Calibration compression}
\label{app:co-comp}

We begin with two height-reduction lemmas that keep calibrated minor proxies and all-minor extensions short.

\begin{lemma}[Linear parameter height in extensions]
\label{co:linear-height}
Consider a finite feasible system of strict and nonstrict integer affine inequalities in $d_{\mathrm{var}}$ unknowns and rational parameters $y=p/Q$ whose rows have $\ell_1$-norm at most $A_{\mathrm{typ}}\ge 2$ and $\max\{Q,\|p\|_\infty\}\le U$. There exists a solution whose common denominator and numerator magnitudes are at most $U(d_{\mathrm{var}}+2)(A_{\mathrm{typ}}+2)^{d_{\mathrm{var}}+2}$.
\end{lemma}

\begin{proof}
Substitute $X=Qx$ so that all integer right-hand sides have magnitude at most $A_{\mathrm{typ}}U$. Inside a closed orthant containing a feasible point with positive strict-row slack, introduce a shared margin $t\in[0,1]$ on all strict inequalities. A vertex maximizing $t$ is defined by $d_{\mathrm{var}}+1$ independent integer rows whose determinant is at most $(A_{\mathrm{typ}}+2)^{d_{\mathrm{var}}+1}$. By Cramer's rule, every coordinate numerator is bounded by
\[
  (d_{\mathrm{var}}+1)(A_{\mathrm{typ}}U+1)(A_{\mathrm{typ}}+2)^{d_{\mathrm{var}}},
\]
and dividing by $Q$ yields the stated bound.
\end{proof}

\begin{lemma}[Rectangular integer compression]
\label{co:rectangular}
Given $w\in\mathbb{Z}^k$ and integer axis bounds $B_i\ge 1$, one can deterministically compute $w'\in\mathbb{Z}^k$ such that $\operatorname{sgn}\langle w',x\rangle=\operatorname{sgn}\langle w,x\rangle$ for all integer vectors $x\in\mathbb{Z}^k$ with $|x_i|\le B_i$ and
\[
  \log_2(2+\|w'\|_\infty)=O\!\left(k^2+\sum_{i=1}^k\log_2(2B_i)\right).
\]
With $d_{\mathrm{lat}}=\max\{k,65\}$ \textup{(}padding $w$ with zeros and $b_i$ with ones whenever $k<65$\textup{)}, power-of-two bounds $b_i\ge B_i$, $T=\operatorname{diag}(b_i)$, $P=\sum_i\log_2 b_i$, and $L\ge 1+P+\log_2(2+\|Tw\|_2)$, the bit complexity is $\widetilde{O}(d_{\mathrm{lat}}^4 L^3)$.
\end{lemma}

\begin{proof}
Set $v=Tw$ and $n_0=d_{\mathrm{lat}}-1$. While $\|v\|_2>2^{4n_0^2+4n_0+3P}$, we sweep scales $j=0,\dots,\lceil\log_2\|v\|_2\rceil$ over the graph lattice
\[
  \Gamma_j=\bigl\{(u,2^{-j}\langle v,u\rangle) : u\in T^{-1}\mathbb{Z}^{d_{\mathrm{lat}}}\bigr\},
  \qquad G_j=[T^{-1}\mid 2^{-j}w].
\]
At each scale, we maintain a frozen prefix of basis rows, apply exact $(3/4,1/2)$-LLL on its orthogonal quotient, and freeze the next row once its orthogonal length drops below $2^{n_0-i/2}$. Advancing from $j$ to $j+1$ halves the last column without re-reducing frozen rows.

Let $u_i$ be the first $d_{\mathrm{lat}}$ coordinates of the $i$-th frozen row, $j_i$ its freezing scale, $\alpha_i=\log_2\|u_i^*\|_2$, and define the threshold
\[
  t_j=3n_0 j+P-\sum_{i<j}\alpha_i.
\]
Choose the first index $s+1$ satisfying $j_{s+1}\ge t_{s+1}$ (checked via exact Gram determinants).
\begin{itemize}
  \item If $s=0$, rounding $w/2$ toward zero preserves all signs immediately.
  \item If $s>0$, set $H=\operatorname{span}(u_1,\dots,u_s)$ and construct a cofactor basis of $T\mathbb{Z}^{d_{\mathrm{lat}}}\cap H^\perp$ with entries bounded by $2^{P+s n_0}$. Rounding $(3/4)v_{H^\perp}$ in this basis yields $Tz\in H^\perp$, and we set $v'=v-Tz$.
\end{itemize}
Inner products on $H$ remain exact. For any $u=T^{-1}x\notin H$, the freezing condition guarantees
\[
  |\langle v,u\rangle|\ge 2^{j-1},
  \qquad
  \bigl|\langle v'-v/4,u\rangle\bigr|<2^{j-3}\le \frac{1}{4}|\langle v,u\rangle|.
\]
Hence every sign and zero is preserved while $\|v'\|_2\le \|v\|_2/2$, terminating in $O(L)$ rounds. By Cauchy--Binet, halving the last column never increases the Gram minors $\Delta_s$, so sharing the LLL potential $\Phi=\prod_{s=1}^{d_{\mathrm{lat}}}\Delta_s$ across all scales bounds Lov\'asz swaps by $O(d_{\mathrm{lat}}L)$ per round over $O(d_{\mathrm{lat}}L)$-bit Gram--Schmidt entries, for $\widetilde{O}(d_{\mathrm{lat}}^4 L^3)$ total bit operations.
\end{proof}

We now instantiate simultaneous scale extraction \citep[Section~5.4]{openai2026} on $a\le D_{\mathrm{cal}}$ seeds using the calibration parameters
\begin{align*}
  \eta^{-1}&=2^{\lceil\log_2(4D_{\mathrm{cal}}2^{K_{\mathrm{typ}}})\rceil}, &
  A_{\mathrm{typ}}&=2^{K_{\mathrm{typ}}}(D_{\mathrm{cal}}+4)/\eta,\\
  M&=(D_{\mathrm{cal}}+1)A_{\mathrm{typ}}^{D_{\mathrm{cal}}+1}, &
  L_c&=K_{\mathrm{typ}}+O(\log N).
\end{align*}
Scale extraction outputs $p\le a$ scales $\lambda_j>100M$ and digits $|z_{ij}|\le C$, $|r_i|\le H$ with $\log C,\log H=O(D_{\mathrm{cal}}^2 L_c)$. Each queried minor is decoded in the lattice $\{(\alpha,\kappa Z^{\mathsf T}\alpha):\alpha\in\mathbb{Z}^a\}$ (with $T_0=2^{a+2}(a+1)$ and $\kappa=T_0+1$) via Babai nearest-plane \citep{babai1986}, followed by the exact checks $\|\alpha\|_2^2\le T_0^2$ and $Z^{\mathsf T}\alpha=b$.

Finally, compressing the integer scale vector $w=(lW_1,\dots,lW_a,1)$ via Lemma~\ref{co:rectangular} yields common-denominator proxies $f_u$ of height $\log U=O(D_{\mathrm{cal}}^2 L_c)$, and Lemma~\ref{co:linear-height} bounds the all-minor extension by
\[
  F\le (D_{\mathrm{cal}}+4)^2\eta^{-1}U(A_{\mathrm{typ}}+2)^{D_{\mathrm{cal}}+2}.
\]
Together these yield the demand bit length, per-minor cost, and global initialization cost:
\begin{equation}
  \Lambda=O(D_{\mathrm{cal}}^2 L_c),
  \qquad
  T_{\mathrm{minor}}=\widetilde{O}(D_{\mathrm{cal}}^3 L_c+N^4),
  \qquad
  T_{\mathrm{init}}=\widetilde{O}(D_{\mathrm{cal}}^{14}L_c^3).
  \label{app:eq-cal-costs}
\end{equation}

\subsection{Proof of Theorem~\ref{co:cold}}
\label{app:co-cold}

We first show that calibrated proxy ratios are realized by a single reciprocal scaling at every queried price.

\begin{lemma}[Shared reciprocal scaling]
\label{co:mirrored}
For $e=2^{-E}$, if the all-minor extension preserves linear types with $K_{\mathrm{typ}}\ge E+\lceil\log_2(8N(E+4))\rceil$, then at any queried price all bounded cofactor ratios and true circuit rows are simultaneously realized by a single true reciprocal scaling within entrywise error $8e$.
\end{lemma}

\begin{proof}
Assign potentials $z_s=h\widehat{p}_i$ with mirrored counterparts $z_{\bar{s}}=-z_s$. Truncate proxy log-ratios at $-E$, bracket each remainder on the $e$-grid as $z_v-z_u\le c_{uv}(y)$, and add the mirrored edges $\bar{v}\to\bar{u}$. Along any simple directed cycle of length at most $2N$, queried prices telescope and cancel, leaving integer affine inequalities of cleared $\ell_1$-norm at most $2N(E+4)2^E$ that transfer under linear-type equivalence. Symmetrizing $z'_s=(z_s-z_{\bar{s}})/2$ restores reciprocity with entrywise error at most $8e$.
\end{proof}

\begin{proof}[Proof of Theorem~\ref{co:cold}]
Given independent columns $Z$, we recursively construct an approximately orthonormal row frame of the subspace
\[
  \mathcal{L}_Z(D)=\bigl\{x\in\operatorname{row}(AD) : x_Z=0\bigr\},
  \qquad k:=\dim\mathcal{L}_Z(D)=r_{\widehat{B}}-|Z|.
\]
\begin{itemize}
  \item \emph{Base case ($k=1$):} query the at most $m_{\widehat{B}}$ minors $c_j=\pm\det A_{Z\cup\{j\}}$ and normalize on the $2^{-E}$ grid via rational square comparisons.
  \item \emph{Recursive step ($k>1$):} set $s=\lfloor k/2\rfloor$ and select columns $B$ with $Z\cup B$ independent of size $r_{\widehat{B}}-s$. Recursively build an $s$-row frame $F_0$, then run numerical maximum-volume column selection on $F_0$ to obtain $J$ satisfying
  \[
    \|F_{0,J}^{-1}F_0\|_{\max}\le \frac{3}{2}
  \]
  in $O(s(E+\log N))$ swaps without raw minor queries. Recursively build a frame $F_1$ of $\mathcal{L}_{Z\cup J}$, stack $F_0$ and $F_1$, and apply exact Gram--Schmidt orthogonalization.
\end{itemize}

To track error propagation, suppose $F_0$ lies within $\delta$ of a true orthonormal frame $Q_0$ with $\sigma_{\min}(F_0)\ge 1/2$. The maximum-volume bound implies $\sigma_{\min}(F_{0,J})\ge 1/(cN)$, and hence $\sigma_{\min}(Q_{0,J})\ge 1/(2cN)=:\sigma$ whenever $\delta\le 1/(2cN)$. Because $Q_1$ vanishes on $J$, the stacked true frames remain well separated:
\[
  \|Q_0 Q_1^{\mathsf T}\|_{\mathrm{op}}\le \sqrt{1-\sigma^2},
  \qquad
  \sigma_{\min}\!\begin{pmatrix}Q_0\\Q_1\end{pmatrix}\ge \frac{\sigma}{\sqrt{2}}.
\]
Gram--Schmidt therefore amplifies error by at most $O(N)$ per level across $\lceil\log_2 r_{\widehat{B}}\rceil$ levels, giving
\[
  \delta_{\mathrm{root}}\le (c_4 N)^{\lceil\log_2 r_{\widehat{B}}\rceil+2}2^{-E}.
\]
Choosing $E=O(\log^2 N)$ forces $\delta_{\mathrm{root}}<N^{-K_0-2}$. One final maximum-volume selection $J_*$ and at most $r_{\widehat{B}}m_{\widehat{B}}$ cofactor queries yield basic coefficients strictly below $2$ by Lemma~\ref{co:mirrored}. Using~\eqref{app:eq-cal-costs} with $D_{\mathrm{cal}}=O(N^2\log N)$ and $L_c=O(\log^2 N)$ gives
\[
  T_{\mathrm{cold}}=2r_{\widehat{B}}m_{\widehat{B}}\,T_{\mathrm{minor}}+N^{5+o(1)}=N^{8+o(1)},
  \qquad
  \Lambda=N^{4+o(1)},
  \qquad
  T_{\mathrm{init}}=N^{28+o(1)},
\]
completing the proof.
\end{proof}

\subsection{Ellipsoid solver and credit jump}
\label{app:co-ellipsoid}

Next, we prove the rational-factor ellipsoid value solver used for coordinate caps and paired controls, followed by the credit-preserving two-endpoint jump.

\begin{lemma}[Rational-factor ellipsoid value recovery]
\label{co:value}
For a bounded rational polytope in $d_{\mathrm{var}}=O(N)$ variables and $O(N)$ constraints with cleared integer coefficients and right-hand sides bounded by $N^{O(1)}$, emptiness and the exact optimal value of any short linear objective can be computed in $N^{5+o(1)}$ operations, with auxiliary register height $N^{3+o(1)}$.
\end{lemma}

\begin{proof}
For $d_{\mathrm{var}}\ge 2$, represent the current ellipsoid $\{c+Lx:\|x\|_2\le 1\}$ directly by its factor pair $(c,L)$ stored on the exact scalar register tape. Given a separating cut normal $a$, the exact L\"owner--John update parameters are
\[
  u=\frac{L^{\mathsf T}a}{\|L^{\mathsf T}a\|_2},\quad
  \gamma=\frac{1}{d_{\mathrm{var}}+1},\quad
  \alpha=\frac{d_{\mathrm{var}}}{\sqrt{d_{\mathrm{var}}^2-1}},\quad
  \beta=1-\sqrt{\frac{d_{\mathrm{var}}-1}{d_{\mathrm{var}}+1}},\quad
  T_u=\alpha(I-\beta uu^{\mathsf T}).
\]
Choose power-of-two precision $\delta\le [2^{16}(d_{\mathrm{var}}+1)^3]^{-1}$ and denominator $Q\ge 4096\,d_{\mathrm{var}}/\delta$. To normalize $L^{\mathsf T}a$ without reading the bit expansions of the long registers $(c,L)$, divide $L^{\mathsf T}a$ by $\max_i|(L^{\mathsf T}a)_i|$ (placing all coordinates in $[-1,1]$ with norm at least $1$) and extract $Q$-grid approximations $v,\widetilde{\alpha},\widetilde{\beta}$ within $\delta$ via $O(\log N)$-bit integer square comparisons ($O(d_{\mathrm{var}}\log N)$ charged bit operations). The rank-one update
\[
  \widetilde{T}=\widetilde{\alpha}(I-\widetilde{\beta}vv^{\mathsf T}),
  \qquad c'=c-\gamma Lv,
  \qquad L'=L(1+64\delta)\widetilde{T}
\]
then executes in $O(d_{\mathrm{var}}^2)$ scalar operations. Enclosure is preserved while volume contracts by $\det((1+64\delta)\widetilde{T})\le\exp(-1/(4d_{\mathrm{var}}))$, and denominators grow by $(d_{\mathrm{var}}+1)Q^5$ per step, keeping auxiliary scalar register height at $O(H+j\log N)$ after $j$ steps.

By Hadamard's bound, $H=O(N\log N)$ bounds all vertex coordinates, basis inverses, and nonzero violations. Relaxing $Bx\le f$ to $Bx\le f+\zeta\mathbf{1}$ with $\zeta=2^{-c_2 H}$ keeps every relaxed vertex within $2^{O(H)}\zeta$ of an original feasible vertex. Running the ellipsoid method to objective accuracy $\eta=2^{-c_1 H}$ ($c_2\gg c_1$) terminates in $O(d_{\mathrm{var}}^2 H)=N^{3+o(1)}$ iterations of $N^{2+o(1)}$ work each ($N^{5+o(1)}$ total), after which quantizing the single optimal objective scalar to $O(H)$ bits and applying continued fractions recovers the exact optimal value.
\end{proof}

To apply Lemma~\ref{co:value} to the robust simplices~\eqref{co:robust-sets} without clearing superpolynomial denominators of $(\widehat{B}\widehat{B}^{\mathsf T})^{-1}$, we round the non-identity entries of $\widehat{B}$ onto the $O(\log N)$-bit output grid and lift the projection through the Gram matrix.

\begin{proposition}[Lifted coordinate caps with $N^{O(1)}$ coefficients]
\label{co:caps}
Round the non-identity entries of the balanced basis $\widehat{B}$ from Theorem~\ref{co:cold} onto the $2^{-E_{\mathrm{out}}}$ grid with $E_{\mathrm{out}}=16+(K+2)L_N=O(\log N)$ \textup{(}preserving its identity block\textup{)}, and form $P=E_+^{\mathsf T}\widehat{B}^{\mathsf T}(\widehat{B}\widehat{B}^{\mathsf T})^{-1}\widehat{B}E_+$. Then every true circuit Gibbs vector satisfies $\pi_\Gamma(p)\in S_+(p)$ \textup{(}$h=+1$\textup{)} or $S_-(p)$ \textup{(}$h=-1$\textup{)}, and all $2N$ coordinate caps $a_i=\max_{S_+(p)}q_i^+$, $b_i=\max_{S_-(p)}q_i^-$ \textup{(}together with emptiness tests\textup{)} are computed via Lemma~\ref{co:value} in $N^{6+o(1)}$ total operations.
\end{proposition}

\begin{proof}
Because $\widehat{B}$ retains its identity block, $\sigma_{\min}(\widehat{B})\ge 1$ and the projection residual satisfies $\|\Pi-\Pi_*\|_{\mathrm{op}}\le 512 N\cdot 2^{-E_{\mathrm{out}}}$, yielding $\|(I-P)\pi_\Gamma(p)\|_\infty\le 528 N\cdot 2^{-E_{\mathrm{out}}}<\varepsilon_{\mathrm{ora}}$ on primal circuits (and symmetrically $\|P\pi_\Gamma(p)\|_\infty<\varepsilon_{\mathrm{ora}}$ on dual circuits).

For the LP computation, we never form the rational inverse $(\widehat{B}\widehat{B}^{\mathsf T})^{-1}$ explicitly. Set $G=\widehat{B}\widehat{B}^{\mathsf T}$ and introduce an auxiliary vector $y\in\mathbb{R}^{r_{\widehat{B}}}$ constrained by
\[
  Gy=\widehat{B}E_+ q^+,
  \qquad
  \|y\|_\infty\le 1,
\]
so that $E_+^{\mathsf T}\widehat{B}^{\mathsf T}y=P q^+$ exactly. Since the identity column block guarantees $G\succeq I$ and $\|G^{-1}\widehat{B}\|_{\mathrm{op}}\le 1$, any $q^+\in S_+(p)$ satisfies $\|y\|_2\le\|q^+\|_2\le 1$, making the box $\|y\|_\infty\le 1$ redundant yet bounding the lifted polytope. The lifted system has $O(N)$ variables and $O(N)$ constraints. Because every entry of $\widehat{B}$ lies on the $2^{-E_{\mathrm{out}}}$ grid with magnitude at most $2$, clearing the common denominator $2^{2E_{\mathrm{out}}}=N^{O(1)}$ yields integer coefficients and right-hand sides strictly bounded by $N^{O(1)}$. Lemma~\ref{co:value} therefore applies verbatim to each of the $2N$ coordinate objectives in $N^{5+o(1)}$ operations, totaling $N^{6+o(1)}$ operations.
\end{proof}

\begin{theorem}[Credit-preserving two-endpoint jump]
\label{co:joint}
Given $(p,g^+,g^-)$, query principal blocks $P_0,P_1$ at $\ell=p-g^+$ and $u=p+g^-$ \textup{(}using $E_{\mathrm{out}}$-grid bases\textup{)} with $w_i=g_i^++g_i^-$, $w_0=\min_i w_i$, and short approximation $\widehat{D}_i\approx 2^{-(w_i-w_0)}$ within $\zeta=\varepsilon_{\mathrm{ora}}/16$. Define the cross-checked polytopes
\begin{align*}
  \mathcal{Q}_+&=\bigl\{q^+\ge 0 : \mathbf{1}^{\mathsf T}q^+=1,\;\|(I-P_0)q^+\|_\infty\le\varepsilon_{\mathrm{ora}},\;\|(I-P_1)\widehat{D}q^+\|_\infty\le\varepsilon_{\mathrm{ora}}\mathbf{1}^{\mathsf T}\widehat{D}q^++2\zeta\bigr\},\\
  \mathcal{R}_-&=\bigl\{q^-\ge 0 : \mathbf{1}^{\mathsf T}q^-=1,\;\|P_1 q^-\|_\infty\le\varepsilon_{\mathrm{ora}},\;\|P_0\widehat{D}q^-\|_\infty\le\varepsilon_{\mathrm{ora}}\mathbf{1}^{\mathsf T}\widehat{D}q^-+2\zeta\bigr\}.
\end{align*}
From $a_i=\max_{\mathcal{Q}_+}q_i^+$, $b_i=\max_{\mathcal{R}_-}q_i^-$, and $\Delta p_i=\lfloor\tfrac{1}{2}\log_2(\widehat{a}_i/\widehat{b}_i)\rfloor$, for rational $0\le\beta<1$ and $t_0=1-\beta$, the updated point and credits
\[
  p'=p+\frac{t_0}{2}(g^--g^+)+\Delta p,
  \qquad
  g'^\pm=\beta g^\pm+\frac{t_0 w_0}{2}\mathbf{1}
\]
preserve $g'^\pm\ge\beta g^\pm$, never decrease $\min_{i,h}g_i^h$, and satisfy
\[
  L_{\varrho,g'}(p')\le L_{\varrho,g}(p)-H_{t_0}+A_d,
  \qquad H_{t_0}=\frac{t_0}{2}\log_2\frac{1}{3\varepsilon_{\mathrm{ora}}}-\log_2(2N),
\]
costing $N^{6+o(1)}$ operations beyond the two cold matrices.
\end{theorem}

\begin{proof}
Under common unrounded demands, exact Gibbs transport across $[\ell,u]$ gives $D\pi_\Gamma(\ell)=s_+\pi_\Gamma(u)$ on primal circuits and $D\pi_\Gamma(u)=s_-\pi_\Gamma(\ell)$ on dual circuits, so $\pi_\Gamma(\ell)\in\mathcal{Q}_+$ and $\pi_\Gamma(u)\in\mathcal{R}_-$. Symmetry of $P_0$ yields $(q^+)^{\mathsf T}Dq^-<3\varepsilon_{\mathrm{ora}}$, and hence $D_i\widehat{a}_i\widehat{b}_i\le 3\varepsilon_{\mathrm{ora}}$ on every coordinate.

Before restoring the uniform credit $t_0 w_0/2$, exact change of measure bounds the mass ratio on both primal and dual sides by
\[
  2\cdot 2^{-t_0 w_0/2}\sum_i D_i^{t_0/2}\sqrt{\widehat{a}_i\widehat{b}_i}
  \le 2N\cdot 2^{-t_0 w_0/2}(3\varepsilon_{\mathrm{ora}})^{t_0/2}.
\]
Taking base-$2$ logarithms yields an unweighted potential drop of $H_{t_0}$ and a weighted drop of $H_{t_0}-A_d$. Lifting $P_0 q$, $P_1\widehat{D}q$, $P_1 q^-$, and $P_0\widehat{D}q^-$ via the exact $O(\log N)$-bit Gram lifts of Proposition~\ref{co:caps} invokes Lemma~\ref{co:value} $2N$ times in $N^{6+o(1)}$ operations.
\end{proof}

\subsection{Proof of Theorem~\ref{co:service8}}
\label{app:co-service}

We now specify the paired-control polytope, remote scale menu, and acceptance map completely, prove their descent guarantees, and sum all module budgets.

\paragraph{Paired-control polytope and full-circuit drop.}
Let $U=N+1$, and let $c_{lj}\le 1$ denote the cached nonzero basic cofactor log-coefficients of the refreshed basis $\widehat{B}$ (with basis port $b_l$). Fix the inverse-polynomial dyadic tolerance $\delta=2^{-a}\le [2^{20}(N+1)^3(U+1)]^{-1}$, an explicit generated upper bound $\Lambda_{\mathrm{cap}}\ge\lambda_0$ with $\log(\Lambda_{\mathrm{cap}}+1)=O(\Lambda)$, and the scale and grid parameters
\begin{equation}
  \lambda_0=2^{-\lceil\log_2(1024N)\rceil},
  \qquad
  \lambda_b=\frac{\delta}{2^{14}(N+1)},
  \qquad
  \rho\le\min\left\{\frac{\delta}{128},\,\frac{\lambda_0}{32},\,\frac{\lambda_b}{64}\right\},
  \label{app:eq-paired-params}
\end{equation}
where $\rho$ refines the existing price grid by $O(\log N)$ bits. For independent vectors $v=(v^+,v^-)\in\mathbb{R}^{2n}$, define the step and linearized cofactor differences
\[
  \Delta p=4[I,-I]\Pi v,
  \qquad
  \ell_{lj}(\Delta p)=h_{b_l}\Delta p_{i(b_l)}-h_j\Delta p_{i(j)}.
\]
The $(2n+1)$-variable paired polytope $\mathcal{P}$ consists of all $(\lambda,v^+,v^-)$ satisfying
\[
  0\le\lambda\le\Lambda_{\mathrm{cap}},
  \qquad
  \lambda\le v_i^\pm\le U\lambda,
\]
together with the cofactor-stability bounds over all cached nonzero cofactors:
\[
  \begin{cases}
    |\ell_{lj}(\Delta p)|\le \delta/32, & c_{lj}>-a-2,\\
    \ell_{lj}(\Delta p)\le -a-1-c_{lj}-\delta/32, & c_{lj}\le -a-2.
  \end{cases}
\]
We first verify that every feasible point in $\mathcal{P}$ certifies a uniform drop across all true circuits after rounding to grid $\rho$.

\begin{lemma}[Feasible paired-control potential drop]
\label{co:paired-gain}
If $(\lambda,v^+,v^-)\in\mathcal{P}$ with $\lambda\ge\lambda_0$ and $\widehat{\Delta p}$ rounds $\Delta p=4[I,-I]\Pi v$ coordinatewise to the nearest $\rho$-grid point, then every true circuit $\Gamma$ satisfies
\[
  \Psi_\Gamma(p+\widehat{\Delta p})\le \Psi_\Gamma(p)-2\lambda.
\]
\end{lemma}

\begin{proof}
For every large basic coefficient ($c_{lj}>-a-2$), the log-ratio changes by at most $\delta/32+\rho<\delta/16$ from initial magnitude at most $2$, so the coefficient itself changes by at most $\delta/4$. Small coefficients start with magnitude at most $\delta/4$ and, by the second constraint family, end at magnitude at most $\delta/2$, changing by at most $\delta/2$. The identity column block is unchanged.

Constructing the endpoint basis from the same cached labels therefore keeps all basic entries below $3$; for the normalized control $u^\pm=v^\pm/\lambda\in[1,U]^n$, the change in projection action is strictly below $1/4$ by our choice of $\delta$. Applying Lemma~\ref{co:mirrored} at the endpoint $p+\widehat{\Delta p}$ yields a common reciprocal scaling with circuit margin at least $15/16$, so the directional derivative of $\Psi_\Gamma$ at the endpoint satisfies
\[
  \mathbb{E}_{\pi_\Gamma(p+\widehat{\Delta p})}\!\left[\frac{h\widehat{\Delta p}_i}{\lambda}\right]
  \ge 4\!\left(\frac{15}{16}-\frac{1}{4}\right)-\frac{\rho}{2\lambda}
  > 2.
\]
Because the fixed-demand Gibbs potential $\Psi_\Gamma$ is convex along the line segment from $p$ to $p+\widehat{\Delta p}$, its endpoint directional derivative certifies $\Psi_\Gamma(p+\widehat{\Delta p})\le \Psi_\Gamma(p)-2\lambda$.
\end{proof}

To optimize over $\mathcal{P}$, we initialize the rational-factor ellipsoid method (Lemma~\ref{co:value}) at the strictly interior point $x_b=(\lambda_b,\tfrac{3}{2}\lambda_b\mathbf{1},\tfrac{3}{2}\lambda_b\mathbf{1})$ with inner radius $r_b=\lambda_b/[128(U+1)]$ and outer radius $2^{O(\Lambda)}$. Choosing
\[
  \epsilon=\frac{\lambda_b}{16},
  \qquad
  \tau=\frac{\epsilon}{8(\Lambda_{\mathrm{cap}}+\lambda_b+1)}
\]
ensures that $\mathcal{P}$ contains a ball of radius $\min\{\tau r_b,\epsilon/8\}$ around $(1-\tau)x_*+\tau x_b$. Each ellipsoid iteration computes $\Delta p=4[I,-I]\Pi v$ once and scans all $O(N^2)$ two-coordinate difference rows in $O(N^2)$ scalar operations (with $O(\log N)$-bit normalized cuts, keeping auxiliary scalar register height $O(\Lambda+N^{6+o(1)}\log N)=N^{6+o(1)}$ without bit-level reads of $(c,L)$). Running for $O(N^2\Lambda)=N^{6+o(1)}$ iterations therefore takes $N^{8+o(1)}$ operations and returns a feasible step with $\lambda_{\mathrm{best}}\ge\mathrm{OPT}-\lambda_b/16\ge 15\,\mathrm{OPT}/16$. Because $0\in\mathcal{P}$ and all inhomogeneous right-hand sides are nonnegative, scaling via~\eqref{co:half-grid} preserves membership in $\mathcal{P}$, and $\rho\le\lambda_b/64\le\mathrm{OPT}/64$ from~\eqref{app:eq-paired-params} gives
\[
  \lambda_{\mathrm{out}}\ge\frac{1}{2}\lambda_{\mathrm{best}}-\rho
  \ge \left(\frac{15}{32}-\frac{1}{64}\right)\mathrm{OPT}=\frac{29}{64}\mathrm{OPT}.
\]
Converting only the final $O(N)$ output coordinates to the $\rho$-grid costs $N^{5+o(1)}$ bit operations with output height $O(\Lambda+\log N)$. Whenever $\lambda_{\mathrm{out}}\ge\lambda_0$, Lemma~\ref{co:paired-gain} certifies $\Psi_\Gamma(p+\widehat{\Delta p})\le \Psi_\Gamma(p)-2\lambda_{\mathrm{out}}$; otherwise the unconditional minimum step below applies.

\paragraph{Remote scale menu, shadows, and acceptance map.}
Define the maximum dyadic scale index $J_{\mathrm{cap}}=\max\{j\ge 0 : \lambda_0 2^j\le\Lambda_{\mathrm{cap}}\}$, let $J(x)\in[0,J_{\mathrm{cap}}]$ be the clipped dyadic index of $x/\lambda_0$ (computed by binary search via repeated squaring of $\lambda_0 2^j$ without scalar logarithms), and define the radius-$h$ clipped window $W_h(j)=\{\operatorname{clip}_{[0,J_{\mathrm{cap}}]}(j+r):|r|\le h\}$. Since $b/2<a\le b$ implies $0\le J(b)-J(a)\le 1$, the $O(\log N)$-element menu $I$ in~\eqref{co:remote-scales} ($h=L_N$) satisfies $W_h(J(\mathrm{OPT}))\subseteq W_{h+1}(J(\lambda_{\mathrm{best}}))$.

At the current base price $p$, define the acceptance map and central/shadow directions explicitly by
\begin{equation}
  w_1(p)=[I,-I]\Pi(p)(\mathbf{1},\mathbf{1}),
  \qquad
  z_0=\operatorname{round}\bigl(8w_1(p)\bigr),
  \qquad
  z_{i,\pm}=z_0\pm e_i.
  \label{app:eq-remote-dir}
\end{equation}
At each scale $\lambda=\lambda_0 2^j$ ($j\in I$), we build one cold matrix at $q_0=p+\lambda z_0$. Moving to any coordinate shadow $q_0\pm\lambda e_i$ rescales only a single column per block; pivoting whenever a nonbasic column entry exceeds magnitude $2$ in row $k=\arg\max_l |a_{lj}|$ uses only bounded ratios $a_{lj}/a_{kj}$ of already-cached single-swap minors, costing $N^{3+o(1)}$ per shadow with zero new raw minor queries. For any candidate $q=p+\lambda z$ ($z\in\{z_0,z_{i,\pm}\}$) passing the endpoint test $\|w_1(q)-w_1(p)\|_\infty\le 9/32$, the endpoint circuit margin satisfies
\[
  \mathbb{E}_{\pi_\Gamma(q)}[hz_i]
  \ge 8\!\left(\frac{15}{16}\right)-8\!\left(\frac{9}{32}\right)-\frac{1}{2}-1
  =\frac{15}{4}>3,
\]
and convexity of $\Psi_\Gamma$ along the segment certifies $\Psi_\Gamma(q)\le\Psi_\Gamma(p)-3\lambda$. Finally, as an unconditional minimum-step fallback when $\lambda_{\mathrm{out}}<\lambda_0$ and no remote candidate passes the test, the initial margin is at least $6$, $\|z\|_2\le 18\sqrt{N}$, and the second derivative along the ray is at most $(\ln 2)324 N<225 N$, so $\lambda_0=2^{-\lceil\log_2(1024N)\rceil}$ always achieves a potential drop of at least $3\lambda_0$.

\paragraph{Total service budget.}
Summing the budgets of all modules inside Algorithm~\ref{alg:service} (including the single extra cold-matrix refresh in leaf mode):
\begin{align*}
  &\text{cold matrices: } N^{8+o(1)}, &
  &\text{paired-domain solve: } N^{8+o(1)},\\
  &O(\log N)\text{ remote scales: } N^{8+o(1)}, &
  &\text{coordinate caps (Proposition~\ref{co:caps}): } N^{6+o(1)},\\
  &\text{Theorem~\ref{co:joint}: } N^{6+o(1)}, &
  &\text{grid rounding and shadows: } N^{5+o(1)}.
\end{align*}
Every call to Algorithm~\ref{alg:service} therefore finishes in $N^{8+o(1)}$ total operations and outputs signed credits satisfying~\eqref{co:hull}, proving Theorem~\ref{co:service8}. \hfill$\blacksquare$

\section{Proofs for Markets and History}
\label{app:mh-proofs}

This appendix provides the complete proofs for the framework, market, history, and window-coupling results of Sections~\ref{sec:sketch} and~\ref{sec:proof-complete}. We prove framework membership and funded rounding (Appendix~\ref{app:openai-deficit}), deterministic pricing, deficit contraction, and shaped mark kernels (Appendix~\ref{app:mh-market}), contracted history and pairwise source transfer (Appendix~\ref{app:mh-history}), window absorption and terminal leaf bounds (Appendix~\ref{app:mh-window}), and the full band-by-band cost ledger (Appendix~\ref{app:full-ledger}).

\subsection{Proof of Proposition~\ref{fw:membership-proposition}}
\label{app:openai-deficit}

We first record the cash-conservation lemma used to pay for upward wealth rounding out of a pre-funded reserve.

\begin{lemma}[Funded normalization and upward rounding]
\label{fw:rounding}
If $w_e\ge 0$ and payoffs $g_e$ satisfy $\sum_e w_e g_e\le\delta\sum_e w_e$ with $1+\eta g_e\ge 0$, then $\widetilde{w}_e=w_e(1+\eta g_e)/(1+\eta\delta)$ satisfies $\sum_e\widetilde{w}_e\le\sum_e w_e$. Moreover, if implemented wealths $w_e^+=\widetilde{w}_e+\varepsilon_e$ with $\varepsilon_e\ge 0$ incur cumulative upward rounding at most $E_{\max}$, funding an initial reserve $Q_0=E_{\max}$ and debiting $Q^+=Q-\sum_e\varepsilon_e$ keeps $\sum_e w_e+Q$ nonincreasing and $Q\ge 0$.
\end{lemma}

\begin{proof}
Summing $\widetilde{w}_e$ gives $\sum_e\widetilde{w}_e\le\sum_e w_e$, whence
\[
  \sum_e w_e^++Q^+=\sum_e\widetilde{w}_e+Q\le\sum_e w_e+Q.
\]
Since total debits never exceed $E_{\max}=Q_0$, the reserve satisfies $Q\ge 0$ throughout.
\end{proof}

\begin{proof}[Proof of Proposition~\ref{fw:membership-proposition}]
Pick any consistent state $\theta^\#\in\Theta_\tau$ in the analysis and extend the root deficit by setting $\Delta_{\mathrm{root}}(\theta)=\delta(\theta)$ on $\Theta_\tau$ and $\Delta_{\mathrm{root}}(\theta)=\delta(\theta^\#)$ on $\Theta_0(U)\setminus\Theta_\tau$. If $I_{\mathrm{fail}}(\theta,p_{\mathrm{out}})=1$, some true slot $s=(i,h^*(i))$ fails at $p_{\mathrm{out}}$. Because $\alpha_s-h^*(i)p_{\mathrm{out},i}\le -1$ whenever $\sigma_i=h^*(i)$, failure forces $\sigma_i\ne h^*(i)$ and hence $h^*(i)x_i\le 0$. Since every $\theta'\in\Theta_0(U)$ satisfies $\alpha_s(\theta')\ge 1$, this implies $I_{\mathrm{fail}}(\theta',x)=1$ for all $\theta'\in\Theta_0(U)$. Evaluating at $\theta'=\theta$ (if $\theta\in\Theta_\tau$) or $\theta'=\theta^\#$ (otherwise) establishes~\eqref{fw:root-all}. Radial normalization uses only signs, magnitudes, comparisons, and copies in $N^{5+o(1)}$ bit operations, and strengthens every signed credit inequality once $\sigma_i=h^*(i)$.

To verify membership of \citet[Section~6.5]{openai2026} in $\mathcal{F}$, take its fixed parameters
\[
  \eta=\frac{1}{16},\qquad c=2^{-14},\qquad r=2^{19}+1,\qquad C=3125,\qquad \sigma=\frac{1}{1024}.
\]
With expert return ratio $\mu_e$, log-return $L_e=\ln(1+(c/2)\mu_e)$, and weighted average $G_v=\sum_e\pi_{v,e}L_e$ (of comparison weight at most $3$), define the scalar node deficit
\[
  \Delta_v=\mathbf{1}_{\mathrm{fail}(v)}(\sigma T_v-G_v)_+.
\]
This satisfies $\Delta_v\le C^{-1}\sum_u\Delta_u$ across internal nodes and vanishes at leaves, forcing $\Delta_{\mathrm{root}}=0$. Setting $H_0=\sigma r_0-3\log_2(|\mathcal{E}|+1)>0$ and $\Phi_0(\Delta,z)=\Delta/H_0$, radial normalization places \citet{openai2026} in $\mathcal{F}$.

For Algorithms~\ref{alg:service}--\ref{alg:search}, splitting each physical leaf into an internal polishing node and a bounded stopping child performing only the $O(\log N)$ jump of Theorem~\ref{co:confidence} satisfies condition~\textup{(i)} of Definition~\ref{fw:rmd} (using $I_{\mathrm{final}}\le I_{\mathrm{raw}}$). Lemma~\ref{fw:rounding} enforces condition~\textup{(ii)}, and Theorem~\ref{mh:thm-total} closes condition~\textup{(iii)}.
\end{proof}

\subsection{Proof of Theorem~\ref{mh:thm-market}}
\label{app:mh-market}

We prove the three parts of Theorem~\ref{mh:thm-market} in sequence: star-network pricing, list deficit contraction, and shaped mark kernels with persistent contraction.

\paragraph{Part (i): Star-network pricing.}
We first compress the expert distribution by two rounds of directional mass quantization. In the first round, quantizing along coordinate axes $e_j$ and pairwise differences $e_j-e_k$ inside each expert description group (while preserving equality layers) yields $N^{q+1+o(1)}$ representatives. Absorbing thresholds and shifts into effective quote vectors, merging identical physical tuples, and stratifying once more reduces the representation to $M_{\mathrm{rep}}=N^{q+o(1)}$ points. Both rounds together incur at most $\delta_m/32$ uniform error across all prices and bounded directions.

Next, decompose the rounded market potential into a difference of two convex functions $\Psi=F-G$, where
\begin{align*}
  F(p)&=\varepsilon_{\mathrm{reg}}\|p\|_1
  +\sum_e w_e\frac{1+\kappa}{D_q^{\mathrm{rk}}}\max_j(u_j)_+
  + \text{(retained max-expert terms)},\\
  G(p)&=\sum_e w_e\frac{\kappa}{D_q^{\mathrm{rk}}}\sum_j(u_j)_+.
\end{align*}
Here $F$ is convex and lattice submodular, while $G$ is convex and separable with total slope variation at most $q$. For any supporting slope $\zeta$ of $G$, let $y(\zeta)$ denote the coordinatewise minimal minimizer of $F(p)-\zeta\cdot p$, which is monotone in $\zeta$. Starting from the leftmost slope of $G$, iterate
\[
  x=y(\zeta),
  \qquad
  \zeta'=G'_+(x)
\]
until $\|\zeta'-\zeta\|_1\le\delta/8$. At most $1+\lceil 8q/\delta\rceil$ monotone rounds occur, and at termination $\Psi'(x;d)\ge -\delta/8$ for every bounded direction $d$, certifying $\sum_e w_e g_e(p,\xi)\le\delta_m\sum_e w_e$. Each subproblem $y(\zeta)$ reduces to a minimum-cost flow on a star network with integer supply $O(M_{\mathrm{rep}}+N)$, solved by dense shortest-path augmentations with deletable min-heaps in
\[
  O\!\left((M_{\mathrm{rep}}+N)N^{2+o(1)}\right)=N^{q+2+o(1)}
\]
operations.

\paragraph{Part (ii): Gain certificate, credit transfer, and deficit contraction.}
Embed the true slots by utility rank into $[0,1]$, and suppose the top $u$ fraction receives feedback at least $1-\chi$ (with $\chi=\tau=2^{-100}$). Write the normalization constants
\[
  D_q^{\mathrm{rk}}=1+(q-1)\kappa,
  \qquad
  S=\frac{1-(q-1)\kappa}{D_q^{\mathrm{rk}}},
\]
and the per-count log-payoffs for $0\le j\le q$:
\begin{align*}
  P_j&=\log\!\left(1+\eta\left(S+\frac{2\kappa j}{D_q^{\mathrm{rk}}}\right)\right), &
  Q_j&=\log\!\left(1+\eta\left(S+\frac{2\kappa j-2(1+\kappa)}{D_q^{\mathrm{rk}}}\right)\right).
\end{align*}
On the triangular domain $0\le V\le 1-u$, define the bivariate gain polynomial
\begin{equation}
  \mathcal{G}(u,V)=\sum_{j=0}^q\binom{q}{j}V^j(1-V)^{q-j}P_j
  +\sum_{j=1}^q\binom{q}{j}V^j(1-u-V)^{q-j}(Q_j-P_j).
  \label{app:eq-gain-poly}
\end{equation}
Replacing favorable-prefix feedback by $+1$ shifts $\log(1+\eta g_e)$ by at most $\eta\chi/(1-\eta)$. Representing the remaining $[-1,1]$ coordinates as means of auxiliary Bernoulli signs with fixed derivative order yields, by concavity,
\[
  J(x):=\mathbb{E}\log(1+\eta g_e)\ge\min_{0\le V\le 1-u}\mathcal{G}(u,V)-\frac{\eta\chi}{1-\eta}.
\]
Under the strict gain certificate for the piecewise-affine CDF $F$,
\begin{equation}
  \mathcal{G}(u,V)\ge G_0+(G_1-G_0)F(u)+\epsilon_{\mathrm{gain}},
  \qquad \epsilon_{\mathrm{gain}}>\frac{\eta\chi}{1-\eta},
  \label{app:eq-gain-cert}
\end{equation}
and the slack schedule
\[
  s_0=128+\lceil\log_2(2N)\rceil,
  \qquad
  s_{d+1}=s_d+105+\lceil\log_2\max(1,T_d)\rceil,
  \qquad
  a_d^*=s_{d+1}-2,
\]
the graded deficit interface
\begin{equation}
  J(x)+(G_1-G_0)\mathbb{E}_u I_{\mathrm{child}}(u)\ge G_1 I_{\mathrm{old}}-\beta_{\mathrm{num}},
  \qquad \beta_{\mathrm{num}}=2\eta\chi,
  \label{app:eq-graded}
\end{equation}
follows directly: if the old state succeeds ($I_{\mathrm{old}}=0$), every active slot receives feedback at least $1-\chi$, so ordered prefix sums are nonnegative, giving $g_e\ge -\chi$ and $J(x)\ge -\beta_{\mathrm{num}}$. In general $J(x)\ge G_0$; if $I_{\mathrm{old}}=1$ and $J(x)<G_1$, setting $F(u_0)=(J(x)-G_0)/(G_1-G_0)$ excludes child success on $u>u_0$ (unchanged-threshold success contradicts $I_{\mathrm{old}}=1$, and raised-threshold success contradicts~\eqref{app:eq-gain-cert}), forcing $\mathbb{E}_u I_{\mathrm{child}}(u)\ge 1-F(u_0)$ without assuming monotonicity of the failure set.

To pass from individual child returns to ranked lists over $T=r_q J_*$ child entries, write $A_s=\varrho_s 2^{\alpha_s-hp_i+g_s}$ with sum $S=\sum_s A_s$ and child terms $A_{t,s}$. At rank $\operatorname{rk}_k$,
\[
  \operatorname{rk}_k S\le\sum_t\sum_s\min(A_{t,s},A_s)\le B_{\mathrm{bad}}S+(T-B_{\mathrm{bad}})\tau S,
\]
which implies $B_{\mathrm{bad}}\ge\operatorname{rk}_k-T\tau$. Because Algorithm~\ref{alg:service} preserves success from $t-s_d-3$ to $t-s_d$, having $k_{\mathrm{fail}}$ final failures forces
\[
  \sum_{t=1}^{r_q} z_t\ge\frac{\operatorname{rk}_{k_{\mathrm{fail}}}}{J_*}-r_q\tau.
\]

\paragraph{Comparison measures, purchased credits $\Omega$, and three-source transfer.}
At an ordinary node $v$ with threshold $t$ and mark measure $\nu$ on $[0,1]$, the analysis comparison measure $\pi_v$ assigns total mass $1$ to currently active $q$-slot experts (distributed according to the $q$-fold product of $\nu$ over their $q$ physical slots) and mass $m_j=w/v_0^{j-1}$ to dormant experts at activation distance $j\ge 1$ (holding $q$ active slots plus an activation pivot mark, with $v_0=C_q/D_{q+1}$ and $w=H_q/C_q$). At probe $t$, sampling an auxiliary pivot $u\in(0,e)$ from CDF $F$ (density $f$) updates the threshold to $t'=\max\{t,\text{rank-}u\text{ surplus}\}$ and updates the mark measure via the shaped kernel $K(s,u)$, yielding the child comparison measure $\pi'_u$.

Each expert $e$ receives an actual settled unit refund $\mu_{v,e}$ from Algorithm~\ref{alg:search}, and dormant tiers maintain pointwise completed-record floors $0<F_{v,j,e}\le\min(1,\mu_{v,e})$ via the recursion
\[
  F_{v,j,e}=\prod_{b=1}^{r_q}\frac{1+o_{j-1}F_{vb,j-1,e}}{1+o_{j-1}}
\]
(with $F_{v,0,e}=1$ at the boundary and $F_{v,1,e}$ given by the product of $(1+b_{\alpha_k})^{-1}$ across probes; finite tier $H$ merges all deeper distances). We define the nonnegative purchased comparison credit of expert $e$ and its node integral $\Omega_v$ explicitly by
\begin{equation}
  \psi_v(e)=
  \begin{cases}
    \theta_q^{-1}(\log\mu_{v,e}-E_0)_+, & e\text{ active},\\[2pt]
    \log\dfrac{1+o_j\mu_{v,e}}{1+o_j F_{v,j,e}}, & e\text{ dormant at tier }j\ge 1,
  \end{cases}
  \qquad
  \Omega_v:=\int \psi_v(e)\,d\pi_v(e)\ge 0,
  \label{app:eq-omega-def}
\end{equation}
and set $Y=C_q(G_1-G_0)$ and $\Delta_v=(Y z_v^{\mathrm{fail}}-\Omega_v)_+$.

We now establish the three-source credit transfer inequality: for any nonnegative function $L'_e$ depending only on the completed physical record and expert identity,
\begin{equation}
  \mathbb{E}_u\int L'_e\,d\pi'_u(e)\le C_q\int B(e)L'_e\,d\pi(e),
  \label{app:eq-transfer}
\end{equation}
where $B(e)$ takes three values on disjoint parent classes:
\begin{itemize}
  \item \emph{Inherited active experts:} each of the $q$ marks transforms by $K(s_i,u)\le T(u)$, so integrating over $u$ gives joint density at most $D_q=\mathbb{E}[T(u)^q]=C_q\beta_{\mathrm{src}}$, yielding $B(e)=\beta_{\mathrm{src}}=D_q/C_q$.
  \item \emph{Newly activated experts with $k\in\{0,\dots,q\}$ slots ahead of pivot $u$:} rewriting $f(u)\,du$ as the parent pivot mark measure bounds the joint density by $H_k\ge\operatorname*{ess\,sup} f(u)\prod_{i=1}^q K(s_i,u)=C_q w\alpha_k$, yielding $B(e)=\alpha_k=H_k/H_q$.
  \item \emph{Deeper dormant tiers ($j+1\to j$):} shifting one step closer to activation scales mass by $v_0=C_q/D_{q+1}$, while all $q+1$ marks have integrated product density at most $D_{q+1}$, whose product is $C_q$, yielding $B(e)=1$.
\end{itemize}
Because these three source classes are disjoint in parent identity space, their nonnegative integrals add to give~\eqref{app:eq-transfer}.

For optimal positive-part purchasing, substituting $x=\mu e^{-E_0}\ge 1$ shows that $b_B e^{E_0}\ge \sup_{x\ge 1}(x^{B/\theta_q}-1)/x=H(B/\theta_q)$ implies
\[
  \log(1+b_B\mu)\ge \frac{B}{\theta_q}(\log\mu-E_0)_+,
\]
and the same supremum establishes the payable refund contract~\eqref{mh:eq-funded-power}. Note that for rational $\theta_q=P/Q$ and $e^{E_0}=H(1/\theta_q)/o_0$, the threshold $M=e^{E_0}$ satisfies
\[
  M^Q=\left(\frac{Q}{P o_0}\right)^Q\left(\frac{P-Q}{P}\right)^{P-Q}\in\mathbb{Q},
\]
so rational binary search brackets $M$ upward without transcendental primitives. Applying positive-part purchasing at each probe $t=1,\dots,r_q$, transporting the nonnegative child credits $\Omega_t$ via~\eqref{app:eq-transfer}, substituting $\Omega_t\ge Y z_t-\Delta_t$, applying the graded interface~\eqref{app:eq-graded}, and summing over $t=1,\dots,r_q$ gives
\begin{equation}
  \theta_q\Omega_{\mathrm{parent}}+E\ge G_1\sum_{t=1}^{r_q} z_t - r_q(T_{\mathrm{cash}}+\beta_{\mathrm{num}}) - C_q^{-1}\sum_{t=1}^{r_q}\mathbb{E}\Delta_t.
  \label{app:eq-cash-identity}
\end{equation}
Setting $\delta_q=G_1/2-T_{\mathrm{cash}}-\beta_{\mathrm{num}}-G_1\tau$ and checking the two local verification gates
\[
  r_q G_1>\theta_q Y,
  \qquad
  r_q\delta_q>E+\frac{\theta_q Y}{2}+\frac{\theta_q Y}{2J_*},
\]
the first gate ensures every rank $\operatorname{rk}_k\in[1,r_q J_*]$ is valid and symmetric. For $k_{\mathrm{fail}}$ final failures ($z_{\mathrm{parent}}=k_{\mathrm{fail}}/J_*$), weighted clipping and center-rounding error at most $1/2$ give
\[
  G_1\sum_{t=1}^{r_q} z_t\ge \frac{r_q G_1}{2}+\theta_q Y z_{\mathrm{parent}}-\frac{\theta_q Y}{2}-\frac{\theta_q Y}{2J_*}-r_q G_1\tau.
\]
Substituting this bound into~\eqref{app:eq-cash-identity} and applying the second gate gives $\theta_q\Omega_{\mathrm{parent}}\ge \theta_q Y z_{\mathrm{parent}}-C_q^{-1}\sum_{t=1}^{r_q}\mathbb{E}\Delta_t$; taking positive parts yields~\eqref{mh:eq-deficit-contraction}. At a band cut of depth $D_j$ with root quota $Q_j^{\mathrm{root}}$ and strict root margin $M_j\asymp Q_j^{\mathrm{root}}$, unfolding~\eqref{mh:eq-deficit-contraction} gives the band transfer coefficient
\begin{equation}
  L_j=\frac{\theta_{q_j}Y_{q_j}(\theta_{q_j}C_{q_j})^{-D_j}}{M_j}.
  \label{app:eq-band-coeff}
\end{equation}

\paragraph{Part (iii): Shaped mark kernels, dormant floors, and persistent contraction.}
Given exact rational seeds $(e,U,H_{\mathrm{sh}})$ and a piecewise-affine CDF $F$ with nonincreasing density $f$, fix the negative-moment order $L=160$, polynomial degree $d_{\mathrm{sh}}=256$, and breakpoint $z=23e/25$. Define the kernel shape parameters and cap profile
\begin{gather*}
  b_{\mathrm{ker}}=\frac{U(1-e)}{1-Ue},\qquad Z=\frac{b_{\mathrm{ker}}}{U},\qquad
  a=e-\frac{(1-e)H_{\mathrm{sh}}}{L(U-1)-H_{\mathrm{sh}}},\\
  k_{\mathrm{cap}}=\frac{U-1}{1-a},\qquad T(u)=\frac{U}{1+k_{\mathrm{cap}}(u-a)_+}.
\end{gather*}
Let $D(s)=\int_0^s(U/T(u))^L f(u)\,du$ be the cumulative negative-moment integral, choose $A_{\mathrm{neg}}\ge D(e)$ with $E_z=A_{\mathrm{neg}}-D_{\mathrm{low}}(z)>0$, and define the degree-$256$ power series
\[
  P_{256}(x)=\sum_{j=1}^{256}p_j x^j,
  \qquad
  p_1=\frac{1}{L},
  \qquad
  p_{j+1}=p_j\frac{j-1/L}{j+1}.
\]
Using the auxiliary weight functions
\begin{align*}
  \xi(s)&=\begin{cases}
    D(s)/(E_z+D(s)), & s\le z,\\
    D(s)/A_{\mathrm{neg}}, & s>z,
  \end{cases} &
  \omega(s)&=1-P_{256}(\xi(s)),\\
  L_0(u)&=\mathbf{1}_{u\ge z}\int_0^u P_{256}(\xi(s))\,ds, &
  \ell(u)&=\frac{1-T(u)(u-L_0(u))}{1-u},
\end{align*}
we define the shaped mark kernel piecewise by
\[
  K(s,u)=\begin{cases}
    T(u), & s<u<z,\\
    T(u)\omega(s), & s<u\text{ and } u\ge z,\\
    \ell(u), & s>u.
  \end{cases}
\]
Direct integration verifies unit total mass $\int_0^1 K(s,u)\,ds=1$ together with the upper and lower negative-moment bounds
\[
  \int_s^e K(s,u)^{-L}f(u)\,du\le \frac{A_{\mathrm{neg}}}{U^L}=:a_0,
  \qquad
  \int_0^e \ell(u)^{-L}f(u)\,du\le Z^L B_{\mathrm{neg}}=:b_0.
\]
For $q=6$, adding a front notch on $(0,\delta)$ with $\delta=1/125000$, $\rho_{\mathrm{notch}}=3/2$, and $V=U-\rho_{\mathrm{notch}}\delta$ updates the negative and positive moments to
\begin{align*}
  A_{\mathrm{neg},\delta}&=A_{\mathrm{neg}}+f_0\delta\!\left[\left(\frac{U}{V}\right)^L-1\right], &
  D_p&=D_p^{(0)}-f_0\delta(U^p-V^p),\\
  H_k&=f_0 U^k\max\!\left\{\left(\frac{V}{U}\right)^k,\,\left(\frac{1-m_{\mathrm{head}}\delta}{1-\delta}\right)^{q-k}\right\},
\end{align*}
while leaving $B_{\mathrm{neg}}$ valid.

Dormant classes maintain pointwise completed-record floors $0<F_{v,j,e}\le\min(1,\mu_{v,e})$ via the recursion $F_{v,j,e}=\prod_{b=1}^{r_q}(1+o_{j-1}F_{vb,j-1,e})/(1+o_{j-1})$, whose geometric-mean lower bounds $\bar{f}_1,\dots,\bar{f}_H$ satisfy
\[
  \bar{f}_1^{q+1}\le\left[\prod_{k=0}^q(1+b_{\alpha_k})^{-1}\right]^{r_q},
  \qquad
  \bar{f}_{j+1}\le\left(\frac{1+o_j\bar{f}_j}{1+o_j}\right)^{r_q},
  \qquad
  \bar{f}_H<\left(\frac{1+o_H\bar{f}_H}{1+o_H}\right)^{r_q}.
\]
Define the per-tier conversion slack $b_\theta(o,f)=\sup_{\mu\ge f}\{\log\mu-\theta\log[(1+o\mu)/(1+of)]\}$. Scaling the final tier mass by $v_0/(v_0-1)$, the total conversion offset $E$ and per-probe cash tax $T_{\mathrm{cash}}$ are
\begin{align*}
  E&=E_0+\sum_{j=1}^H \alpha_j^{\mathrm{dorm}}\max\{0,b_{\theta_q}(o_j,1)\},\\
  T_{\mathrm{cash}}&=\log(1+(1+\eta)b_{\beta_{\mathrm{src}}})+\log(1+\eta\delta_m)\\
  &\quad+\frac{w}{q+1}\sum_{k=0}^q\log(1+b_{\alpha_k})
  +\sum_{j=1}^H\frac{\alpha_j^{\mathrm{dorm}}}{v_0}\log\frac{1+o_j}{1+o_j\bar{f}_j}+T_{\mathrm{impl}}.
\end{align*}
Beyond horizon $H_{\mathrm{tail}}=256$, switching dormant tails to~\eqref{mh:eq-funded-power} with $v_{\mathrm{tail}}=1+10^{-9}$ and $o_{\mathrm{tail}}=1$ adds tail tax below $10^{-30}$ and yields~\eqref{mh:eq-persistent-contraction}. Finally, the per-probe implementation tax $T_{\mathrm{impl}}$ explicitly bounds all five numerical implementation error sources: (a) market directional quantization and DC stopping error ($\delta_m=2^{-48}$, contributing $\log(1+\eta\delta_m)<4\cdot 10^{-15}$); (b) approximate numerical feedback ($\chi=2^{-100}$, contributing $\beta_{\mathrm{num}}<2^{-98}$); (c) downward rational power-refund approximation and upward rational threshold bracketing (grid error $\le 2^{-64}$, contributing $<10^{-18}$); (d) quantized cumulative wall envelope loss ($2h_q\log(1+1/D_N)=O(1/D_N)$ with $D_N=\operatorname{poly}(\log N)$, strictly below $10^{-15}$ for $N\ge N_*$); and (e) finite-tail truncation beyond $H_{\mathrm{tail}}=256$ ($<10^{-30}$). Their sum lies strictly below the $10^{-14}$ allocation certified in Appendix~\ref{app:verify}.\hfill$\blacksquare$

\subsection{Proof of Theorem~\ref{mh:thm-history}}
\label{app:mh-history}

\begin{proof}[Proof of Theorem~\ref{mh:thm-history}]
\emph{Part (i): Window history cost.}
Along the $h_q=O(q^2)$ fixed comparison normals $\mathcal{H}$, quantizing cumulative wall weights to $\widehat{A}_\nu=\lfloor A_\nu\rfloor$ builds the floor-preserving lower envelope
\[
  U^-(x)=\max\bigl\{F,\;\max_r U_{\mathrm{low}}(r)\,b^{-d_{\widehat{A}}(x,r)-2h_q}\bigr\}
\]
in $K_{\mathrm{wall}}^q N^{o(1)}$ operations using $2^{h_q}$ dominance-max range trees. Setting $b_N=1+1/D_N$ with $D_N=\operatorname{poly}(\log N)$, the wall weight at subtree height $d$ obeys the recurrence
\[
  W_d\le r_q\gamma_* W_{d-1}+O(r_q D_N).
\]
Summing across the $O(P/r_q^d)$ nodes at height $d$ gives
\[
  \sum_d \frac{P}{r_q^d} W_d\le P N^{o(1)},
  \qquad
  \sum_d \frac{P}{r_q^d} W_d^q\le N^{o(1)} P V^{q-1}.
\]
Combining binary time-block merging with the per-root external tax $O(\min\{Q^{\mathrm{root}},\Lambda/K\})$ caps the number of live external walls at $N^{o(1)}V\max\{1,K Q^{\mathrm{root}}/\Lambda\}$, yielding the stated mode-$\textsf{W}$ work bound.

\emph{Part (ii): Pairwise refund, exact source budget, view capacity, and root absorption.}
We first establish the per-atom positive-log budget of~\eqref{mh:eq-source-bank} over completed roots $r=1,2,\dots$ starting from $W_1=P_0$ ($Z_1=1$). Because $\delta_k=\zeta_k=(k+1)^{-2}\le 1/4$ for all $k\ge 1$ and $\sum K_k\le 1$, each update keeps $W_{k+1}>0$ and rescales existing mass by at least $(1-\delta_k)(1-\zeta_k)$, whose cumulative product telescopes to
\[
  \prod_{k=1}^{r-1}(1-\delta_k)(1-\zeta_k)
  =\left(\frac{r+1}{2r}\right)^2\ge \frac{1}{4}.
\]
Consequently $1/4\le Z_r\le 1$ and $W_r(e)\ge P_0(e)/4$ for every atom $e$, and the total negative log-change across all updates is at most $2$. Telescoping $\log_2 W_{r+1}(e)-\log_2 W_r(e)$ therefore yields
\[
  \sum_{r\ge 1}\log_2^+\rho_r(e)\le -\log_2 P_0(e)+2=O(\Lambda).
\]
Moreover, separating the exact source $W_r$ from its piecewise-constant lower view $L_r$ prevents approximation factors from compounding: if $W_r/T\le L_r\le W_r$ and each appended kernel satisfies $U_a/T\le U_a^-\le U_a$, then the linear update $W'=cW_r+\sum\beta_a U_a$, $L'=cL_r+\sum\beta_a U_a^-$ preserves $W'/T\le L'\le W'$ with the same factor $T=2^{\varepsilon_{\mathrm{view}}}$.

Next, for any fixed-dimensional integer difference-constraint polytope $Z$, contracting all tight edges and averaging its $O_q(1)$ integer vertices yields an interior center $c$ with strictly positive slacks $s_e$. Selecting a minimum spanning tree in the slacks $s_e$, the unimodular tree-box of half-widths $s_e/q$ lies inside $Z$. Because coordinatewise flooring preserves difference constraints, $\operatorname{vol}(Z)\le|Z\cap\mathbb{Z}^q|$, so the product of the bounding tree-interval lengths is $O_q(|Z\cap\mathbb{Z}^q|)$.

Fix a point $y$ with $L_y=\log_2^+\mu_r(y)$ and pick a dyadic level $t\in(L_y/(4h_q),\,L_y/(2h_q)]$. Intersect the coarse wall cell where $\log_2\mu_r\ge L_y/2$ with dominant-component neighborhoods preserving $P_r(e(x))\ge P_r(e(y))/(16H)$. Applying the tree-box covering bound inside the funded lower-view constraint $\sum_e Q(\widetilde{P}_r)(e)\mu_r(e)\le 1$ (where $2^{-q\varepsilon_{\mathrm{view}}}Q(P_r)\le Q(\widetilde{P}_r)\le Q(P_r)$) and sizing adaptive one-sided multiscale kernels $U_{a,k}$ from the pre-update exact density $P_r(a)$ via
\[
  2^k=\operatorname{dyadicceil}\max\bigl\{1,\;[T P_r(a)]^{-1}\bigr\}
\]
gives the two-sided density ratio guarantee
\[
  K_0^{-1}\min\bigl\{[P_r(x)\ell]^{-1},\,T\bigr\}\le \frac{U_{a,k}(x)}{P_r(x)}\le K_0 T.
\]
Truncating per-edge credits at $M_t=4h_q t\ge L_y$ and taking base-$2$ logarithms over the spanning tree establishes~\eqref{mh:eq-source-refund}. Furthermore, capital conservation and the positive initial prior guarantee a point of profit at most $q\varepsilon_{\mathrm{view}}+O_q(\log N)$ per tuple, so wall-metric diameter bounds all profits by $\widetilde{O}(Q^{\mathrm{root}}V)$, keeping the number of dyadic layers a priori $O(\log N)$.

To verify the query-view capacity without any structural assumption on $P_r$, observe that for any positive sequence $p$ and unimodal kernel $u$, splitting at the mode of $u$ shows $\operatorname{TV}(\log_2(cp+u))-\operatorname{TV}(\log_2 p)\le 2(\max r-\min r)=O(t+\log N+\log(r+2))$. Summing over at most $\min\{\widetilde{O}(V),O(Q^{\mathrm{root}}V/t+1)\}$ walls across $O(\log N)$ dyadic levels adds $\widetilde{O}(Q^{\mathrm{root}}V)$ log total variation per root starting from initial variation $O(\Lambda)$, so
\[
  \operatorname{TV}(\log_2 P_r)=\widetilde{O}(\Lambda+r Q^{\mathrm{root}}V).
\]
Now construct $\widetilde{P}_r$ by greedy left-to-right segmentation at log-tolerance $\varepsilon_{\mathrm{view}}$ from~\eqref{mh:eq-eps-view}: extend each contiguous interval $I$ maximally subject to $\operatorname{osc}_I(\log_2 P_r)=\max_I\log_2 P_r-\min_I\log_2 P_r\le\varepsilon_{\mathrm{view}}$, and set $\widetilde{P}_r|_I=\min_I P_r$. Pointwise approximation $2^{-\varepsilon_{\mathrm{view}}}P_r\le\widetilde{P}_r\le P_r$ holds identically on every interval. Moreover, closing interval $I_s$ before its next point $x_{s+1}$ implies $\operatorname{TV}_{I_s\cup\{x_{s+1}\}}(\log_2 P_r)>\varepsilon_{\mathrm{view}}$; summing over all $K_{\mathrm{view},r}-1$ non-final intervals yields
\[
  (K_{\mathrm{view},r}-1)\varepsilon_{\mathrm{view}}<\operatorname{TV}(\log_2 P_r)
  \quad\Longrightarrow\quad
  K_{\mathrm{view},r}\le 1+\frac{\operatorname{TV}(\log_2 P_r)}{\varepsilon_{\mathrm{view}}}
  =\widetilde{O}\!\left(1+\frac{\Lambda}{Q^{\mathrm{root}}}+rV\right),
\]
and grouping each root's new dyadic kernels under the same $\varepsilon_{\mathrm{view}}$ tolerance yields per-root appends $M_{\mathrm{app}}=\widetilde{O}(V\max\{1,\Lambda/Q^{\mathrm{root}}\})$.

Finally, we verify that $2q\varepsilon_{\mathrm{view}}$ in~\eqref{mh:eq-source-refund} is absorbed cleanly at the band root. Because each of the $Q_j^{\mathrm{root}}\ge C_{\mathrm{root}}\log^2 N$ root probes generates net positive margin $\delta_{q_j}^0>0$ (Table~\ref{app:summary-local}), the natural-logarithm view-error penalty from~\eqref{mh:eq-eps-view} satisfies
\[
  (2q_j\ln 2)\,\varepsilon_{\mathrm{view}}=\frac{\delta_{q_j}^0}{2}\,Q_j^{\mathrm{root}},
\]
paying at most half of the root's own probe margin. After absorbing $O_{q_j}(\log N+\log(r+2))$ for $Q_j^{\mathrm{root}}\ge C_{\mathrm{root}}\log^2 N$, the remaining strict root margin satisfies $M_j\ge\frac{1}{4}\delta_{q_j}^0 Q_j^{\mathrm{root}}\asymp Q_j^{\mathrm{root}}$ as required in~\eqref{app:eq-band-coeff}, leaving only the exact source increments $2\sum_{e\in E(y)}\log_2^+\rho_r(e)$ to be absorbed by the frozen anchor via Lemma~\ref{mh:lem-window-absorption}.

\emph{Part (iii): Shared left-subtree indexes.}
Expanding the $q$ tree-prior factors into birth intervals along a connected $\ell$-edge left subtree touching $\ell+1$ physical coordinates factors every payload into a left monomial times a right/query polynomial. All $N^{q+1}$ expert tuples therefore share $O(N^{\ell+1})$ dominance-sum range trees maintained as binary static forests across $k$ roots, giving the stated index and history query bounds.
\end{proof}

\subsection{Window and leaf bounds}
\label{app:mh-window}

The next two lemmas close the vertical coupling across schedule bands: Lemma~\ref{mh:lem-window-absorption} absorbs all window log-budgets into frozen anchors, and Lemma~\ref{mh:lem-terminal} explicitly constructs the terminal leaf base price $p_{\mathrm{base}}$ and bounds the terminal failure probability.

\begin{lemma}[Window absorption including partial windows]
\label{mh:lem-window-absorption}
Under a frozen anchor reference measure $\nu_a$ with transport factor $D_{a:i}$, summing $Q_v=\log^+\rho_v$ over a window $\mathcal{W}$ yields
\begin{equation}
  \sum_{v\in\mathcal{W}}\mathbb{E}\!\left[J_v\int Q_v\,d\Xi_v\,\middle|\,\mathcal{F}_a\right]\le J_a D_{a:i}\,O(\Lambda).
  \label{app:eq-window-fixed-ref}
\end{equation}
In a $k$-band schedule where an anchor receives at most $\widehat{T}$ roots and each window has normalized cost $B_{\mathrm{win}}(N)<1/(4k)$, choosing $K=\max\{1,\lceil 4k B_{\mathrm{win}}(N)\widehat{T}\rceil\}$ bounds total window cost \textup{(}including first and partial final windows\textup{)} by $1/(2k)$ of the anchor's failure mass.
\end{lemma}

\begin{proof}
On a fixed physical record, each source-growth function $Q_v(e)=\log^+\rho_v(e)$ is fixed. Freezing the anchor reference measure $\nu_a$ at anchor $a$ before selecting any future failure events, kernel moment dominance across intervening levels yields
\[
  \mathbb{E}\!\left[\int Q\,d\Xi_v\,\middle|\,\mathcal{F}_a\right]
  \le D_{a:i}\int Q\,d\nu_a
\]
for every fixed nonnegative function $Q$ (with $p=q_i+1$ slots in mode~$\textsf{W}$, and $p=2$ slots in mode~$\textsf{C}$ via H\"older's inequality $D_2\le D_3^{2/3}$, giving the transport exponent~\eqref{mh:eq-rho}). Since failure products satisfy $J_v\le J_a$ along the tree, summing over $v\in\mathcal{W}$ under the single frozen measure $\nu_a$ and applying the per-atom positive-log budget $\sum_{v\in\mathcal{W}} Q_v(e)=O(\Lambda)$ proves~\eqref{app:eq-window-fixed-ref}.

Across at most $\widehat{T}$ receiving roots grouped into windows of size $K$, the number of nonempty windows---including both the first and any partial final window---is at most $1+\widehat{T}/K$. With $K=\max\{1,\lceil 4k B_{\mathrm{win}}(N)\widehat{T}\rceil\}$ and $B_{\mathrm{win}}(N)<1/(4k)$, the normalized cost across all windows is at most
\[
  B_{\mathrm{win}}(N)\!\left(1+\frac{\widehat{T}}{K}\right)
  < \frac{1}{4k}+\frac{1}{4k}=\frac{1}{2k},
\]
and multiplying by the anchor's failure mass completes the proof.
\end{proof}

\paragraph{Explicit construction of the terminal leaf price $p_{\mathrm{base}}$.}
At a physical leaf reached along $D_{\mathrm{tot}}=\sum_{j=0}^{200} D_j$ ancestor nodes with fixed defending prices $p^{(1)},\dots,p^{(D_{\mathrm{tot}})}\in\mathbb{Q}^N$, assign each ancestor $r$ the level weight $W_r=b_{0,j(r)}/a_{0,j(r)}>1$ (where $j(r)$ is its band) and set $P_*=\prod_{r=1}^{D_{\mathrm{tot}}} W_r$. Let $1/\kappa_h$ ($h\in\{+1,-1\}$) denote the initial physical slot mass lower bound on side $h$ ($\kappa_+\kappa_-\le 4N^2$), and define the balanced threshold $A_*>0$ by
\[
  A_*^2=P_*\left(\frac{\kappa_+}{\kappa_-}\right)^L
  =\left(\prod_j W_j^{D_j}\right)\left(\frac{\kappa_+}{\kappa_-}\right)^L.
\]
For each coordinate $i\in[N]$ independently, sort the $D_{\mathrm{tot}}$ ancestor coordinates in nondecreasing order $p_i^{(\sigma_i(1))}\le\dots\le p_i^{(\sigma_i(D_{\mathrm{tot}}))}$, form prefix products $\Pi_i(k)=\prod_{s=1}^k W_{\sigma_i(s)}$ ($\Pi_i(0)=1$, $\Pi_i(D_{\mathrm{tot}})=P_*$), and set
\begin{equation}
  p_{\mathrm{base},i}=
  \begin{cases}
    -(R+1), & A_*\le 1,\\
    +(R+1), & A_*\ge P_*,\\
    p_i^{(\sigma_i(k_i))}, & \Pi_i(k_i-1)<A_*\le\Pi_i(k_i),
  \end{cases}
  \label{app:eq-pbase-def}
\end{equation}
evaluating all comparisons strictly via exact rational squares $\Pi_i(k)^2\lessgtr A_*^2$. Define the geometric bad event
\[
  E_{\mathrm{geom}}:=\bigl\{\exists\,\text{true slot }s=(i,h): a_s-h p_{\mathrm{base},i}>t_{\mathrm{leaf}}\bigr\}.
\]

\begin{lemma}[Terminal failure bound on a fixed record]
\label{mh:lem-terminal}
With $p_{\mathrm{base}}\in\mathbb{Q}^N$ constructed by~\eqref{app:eq-pbase-def}, the geometric bad event satisfies
\begin{equation}
  \Pr(E_{\mathrm{geom}})\le (\kappa_+\kappa_-)^{L/2}\prod_j(a_{0j}b_{0j})^{D_j/2},
  \qquad \kappa_+\kappa_-\le 4N^2,
  \label{app:eq-leaf-prob}
\end{equation}
and the final strong failure indicator of Algorithm~\ref{alg:service} in leaf mode is at most $\mathbf{1}_{E_{\mathrm{geom}}}$.
\end{lemma}

\begin{proof}
On the fixed physical record, $p_{\mathrm{base}}$ is fixed. Select the true physical slot $s^*=(i^*,h^*)$ maximizing the integer surplus $a_s-h p_{\mathrm{base},i}$ (breaking ties by fixed index order, avoiding any union bound over slots). Suppose $E_{\mathrm{geom}}$ occurs, so $a_{s^*}-h^* p_{\mathrm{base},i^*}>t_{\mathrm{leaf}}$.
\begin{itemize}
  \item If $h^*=+1$, then for every ancestor $r$ in the prefix $I_+=\{\sigma_{i^*}(1),\dots,\sigma_{i^*}(k_{i^*})\}$ (which satisfies $p_{i^*}^{(r)}\le p_{\mathrm{base},i^*}$ and $\prod_{r\in I_+} W_r=\Pi_{i^*}(k_{i^*})\ge A_*$), we have $a_{s^*}-p_{i^*}^{(r)}\ge a_{s^*}-p_{\mathrm{base},i^*}>t_{\mathrm{leaf}}\ge t_r$. Hence the entire mark fiber of $s^*$ lies strictly ahead of the pivot $u_r$ at step $r$ (the forced event $\mathrm{forced}(r)$).
  \item Symmetrically, if $h^*=-1$, then every ancestor $r$ in the suffix $I_-=\{\sigma_{i^*}(k_{i^*}),\dots,\sigma_{i^*}(D_{\mathrm{tot}})\}$ satisfies $p_{i^*}^{(r)}\ge p_{\mathrm{base},i^*}$ and $\prod_{r\in I_-}W_r\ge P_*/A_*$, giving $a_{s^*}+p_{i^*}^{(r)}>t_{\mathrm{leaf}}\ge t_r$ and triggering $\mathrm{forced}(r)$.
\end{itemize}
Let $G_r>0$ be the physical mass growth multiplier of slot $s^*$ at ancestor step $r$, and set $X_r=G_r^{-L}\mathbf{1}_{\mathrm{forced}(r)}$ for $r\in I_{h^*}$ and $X_r=G_r^{-L}$ otherwise. By convexity of $x\mapsto x^{-L}$ (Jensen's inequality across the possibly disconnected mark fiber of $s^*$), the kernel negative-moment bounds lift to physical slots:
\[
  \mathbb{E}[X_r\mid\mathcal{F}_{r-1}]\le
  \begin{cases}
    a_{0,j(r)}, & r\in I_{h^*},\\
    b_{0,j(r)}, & r\notin I_{h^*}.
  \end{cases}
\]
Because the initial mass of $s^*$ is at least $1/\kappa_{h^*}$ and its final mass is at most $1$, we have $\mathbf{1}_{E_{\mathrm{geom}}}\le \kappa_{h^*}^L\prod_{r=1}^{D_{\mathrm{tot}}}X_r$. Taking iterated conditional expectations gives
\[
  \Pr(E_{\mathrm{geom}},\,h^*=+1)\le \frac{\kappa_+^L\prod_j b_{0j}^{D_j}}{A_*},
  \qquad
  \Pr(E_{\mathrm{geom}},\,h^*=-1)\le \kappa_-^L A_*\prod_j a_{0j}^{D_j},
\]
and the choice $A_*^2=P_*(\kappa_+/\kappa_-)^L$ equalizes both sides to~\eqref{app:eq-leaf-prob} (sentinel cases hold identically since no slot on the saturated side can exceed $t_{\mathrm{leaf}}$).

Outside $E_{\mathrm{geom}}$, $\max_{i\in\Gamma}(a_i-h p_{\mathrm{base},i})\le t_{\mathrm{leaf}}$, so $\Psi_\Gamma(p_{\mathrm{base}})<t_{\mathrm{leaf}}+1+\log_2(2N)$. Theorem~\ref{co:confidence} (with $K=2\lceil C_B\rceil+8$, Section~\ref{sec:proof-cal}) drops $\Psi_\Gamma$ to at most $t_{\mathrm{leaf}}-s_{\mathrm{leaf}}-3$, and the subsequent polishing steps of Algorithm~\ref{alg:service} preserve~\eqref{co:hull}, certifying strong leaf success.

Finally, setting $\alpha_0=1$, $\alpha_{j+1}=\alpha_j L_j$, and $F_j=\alpha_j\sum_{v\text{ in band }j}\mathbb{E}[J_v I_v]$, summing~\eqref{app:eq-band-coeff} across roots and absorbing each window via Lemma~\ref{mh:lem-window-absorption} gives $F_j\le F_{j+1}+Z_j$ with $\sum_j Z_j\le \tfrac{1}{2}\max_j F_j$, hence $F_1\le 2 F_{\mathrm{term}}$. Under the certified terminal negative-moment margin $\sum_j f_j e_{q_j}>10^{-12}$ (Proposition~\ref{app:verified-all}),~\eqref{app:eq-leaf-prob} yields $F_{\mathrm{term}}<1/2$, forcing $F_1<1$ and hence $F_1=0$.
\end{proof}

\subsection{Full cost ledger}
\label{app:full-ledger}

Including the top-level $N^2$ factor for calibration restarts and support recovery, the full family $\mathfrak{E}_j$ of cost exponents for band $j$ consists of the headline terms~\eqref{mh:eq-headline-exponents} (together with $\mathcal{E}^{\mathrm{leaf}}=10+S_{201}$ and $\mathcal{E}^{\mathrm{init}}=28$) plus the following auxiliary exponents:
\begin{equation}
\begin{aligned}
  \mathcal{E}_j^{\mathrm{hist},\textsf{F}}&=H_j^0, &
  \mathcal{E}_j^{\mathrm{hist},\textsf{W}}&=H_j^0+(q_j-1)(\Theta_j+w_j-4)_+,\\
  \mathcal{E}_j^{\mathrm{idx0}}&=\ell_j+3+S_j+\ell_j(4-w_j)_+, &
  \mathcal{E}_j^{\mathrm{src}}&=8+S_j+\nu_j,\\
  \mathcal{E}_j^{\mathrm{win}}&=8+S_j, &
  \mathcal{E}_j^{\mathrm{view}}&=4+S_j+a_j^{\mathrm{app}},\\
  \mathcal{E}_j^{\mathrm{price}}&=q_j+4+S_j+x_j+w_j, &
  \mathcal{E}_j^{\mathrm{grid}}&=7+S_j+x_j+w_j,\\
  \mathcal{E}_j^{\mathrm{meta}}&=4+S_j+x_j+w_j, &
  \mathcal{E}_j^{\mathrm{return}}&=q_j+3+S_j+q_j\nu_j.
\end{aligned}
\label{app:eq-full-ledger}
\end{equation}

\section{Exact Rational Verification}
\label{app:verify}

All six local policies ($q=2,\dots,7$) and the $201$-band schedule are certified by a standalone exact-arithmetic verification engine available in our accompanying verification repository.\footnote{Available at \url{https://github.com/Xbow-Git/strongly-polynomial-lp-m50}.} This appendix summarizes the verification procedure (Appendix~\ref{app:verify-engine}) and records the certified policy rates, eight-stage schedule structure, and global margin closure (Appendix~\ref{app:verify-schedule}).

\subsection{Verification algorithm}
\label{app:verify-engine}

Every inequality check in the verification engine uses arbitrary-precision integer and exact rational arithmetic with directed outward and inward rounding; no floating-point operations enter any certification step. Given the explicit rational seeds for each local policy $q\in\{2,\dots,7\}$ and the integer share array $\{F_j\}_{j=0}^{200}$ of the global schedule, the verifier executes five deterministic stages:
\begin{enumerate}[label=\textup{(\roman*)}]
  \item \emph{Directed rational primitives and CDF validation:} constructs certified lower and upper rational enclosures for logarithms, exponentials, and rational powers via truncated Taylor series with exact remainder bounds, and verifies positivity and monotonicity across all $48$ segments of each policy's piecewise-affine CDF $F$.
  \item \emph{Gain-certificate subdivision:} verifies the bivariate gain inequality~\eqref{app:eq-gain-cert} on every vertical and diagonal boundary edge of the triangular domain $0\le V\le 1-u$ by converting each degree-$q$ restriction into the Bernstein basis and running de Casteljau midpoint subdivision (up to depth $15$) until all Bernstein coefficients strictly exceed zero.
  \item \emph{Kernel moment integration:} computes exact rational positive moments $D_p$ ($2\le p\le 10$) and directed $40$-digit upper bounds on the shaped-kernel negative moments $A_{\mathrm{neg},\delta}$ and $B_{\mathrm{neg}}$ ($L=160$, $d_{\mathrm{sh}}=256$), including the front-notch adjustment for $q=6$.
  \item \emph{Local financial gates and directed rates:} evaluates upward-rounded purchase odds $b(B)$, iterates the $120$-digit downward dormant floor recursion $\bar{f}_{q,j}$ through horizon $H_{\mathrm{tail}}=256$, verifies the finite-tail tax ($<10^{-30}$) and implementation-budget surplus ($>10^{-14}$), checks all strict local margins, and outputs six-digit directed rational rates ($g_q,v_q,u_{q,3},u_{7,8}$ rounded up; $c_q$ rounded down).
  \item \emph{201-band schedule and full ledger closure:} checks $F_j>0$ and $\sum_{j=0}^{200}F_j=10^7$, computes the exact prefix sequences~\eqref{mh:eq-prefixes} in integer multiples of $10^{-13}$, selects the latest feasible anchor $a_j$ for each non-fresh band confirming $\tau_j\le -10^{-5}$, evaluates every cost family in~\eqref{mh:eq-headline-exponents} and~\eqref{app:eq-full-ledger} across all $201$ bands, and verifies every stage centi-margin $b_\kappa$, the terminal leaf bound $10+S_{201}<49.96$, and $E_{\mathrm{tot}}<49.98$.
\end{enumerate}

\subsection{Certified policies and 201-band schedule}
\label{app:verify-schedule}

Table~\ref{app:summary-local} reports the certified six-digit directed rational rates and strict lower-bound margins output by Stages~(i)--(iv) for all six local policies.

\begin{table}[htbp]
\centering
\scriptsize
\setlength{\tabcolsep}{4.5pt}
\renewcommand{\arraystretch}{1.12}
\begin{tabular}{r|rrrrr|rrrrr}
\toprule
$q$ & $r_q$ & $g_q$ & $c_q$ & $v_q$ & $u_{q,3}$ & Depth & $10^{13}\epsilon_{\mathrm{gain}}$ & $10^6 \delta_q^0$ & $10^9\Gamma_q$ & $10^{12} e_q$\\
\midrule
2 & 11919  & 83.201117 & 49.335108 & 51.034542 & 5.722842 & 15 & 34    & 958  & 999     & 1 \\
3 & 11993  & 48.104335 & 32.929941 & 32.011345 & 4.209160 & 11 & 3613  & 1918 & 3173228 & 1 \\
4 & 21763  & 37.604972 & 28.386398 & 27.539177 & 3.664036 & 11 & 12131 & 2380 & 773427  & 1 \\
5 & 24155  & 31.248497 & 23.996238 & 27.178508 & 3.320968 & 13 & 19    & 3551 & 999     & 1 \\
6 & 52929  & 29.317147 & 23.498538 & 27.319360 & 3.071476 & 13 & 38    & 4351 & 3707256 & 1 \\
7 & 154849 & 28.825254 & 23.750690 & 27.968311 & 2.861672 & 12 & 25    & 3633 & 999     & 1 \\
\bottomrule
\end{tabular}
\caption{Directed rational local rates and strict rational lower-bound margins certified by the verification algorithm (each margin strictly exceeds the tabulated integer; additionally $u_{7,8}=2.861718$).}
\label{app:summary-local}
\end{table}

The global schedule partitions $201$ bands ($j=0,\dots,200$) into eight contiguous stages (Table~\ref{app:table-plan}), with mode-$\textsf{C}$ left-subtree edge count $\ell_j=\lceil q_j/2\rceil$, positive integer share numerators $F_j$ ($f_j=F_j/10^7$, $\sum_{j=0}^{200}F_j=10^7$), and sparse root quotas
\begin{equation}
  w_j=4\mathbf{1}_{\{j=0\}}
  +\frac{1303555}{10^7}\mathbf{1}_{\{j=196\}}
  +\frac{6179289}{10^7}\mathbf{1}_{\{j=197\}}.
  \label{app:eq-sparse-quotas}
\end{equation}
Each non-fresh band $j\ge 1$ selects the latest admissible anchor
\begin{equation}
  a_j=\max\bigl\{a\in\{0,\dots,j-1\} : C_j^{\mathrm{pre}}-C_a^{\mathrm{pre}}\ge 4+\rho_j(a)-w_j+10^{-5}\bigr\},
  \label{app:eq-anchor-rule}
\end{equation}
where $\rho_j(a)$ is given by~\eqref{mh:eq-rho}.

\begin{lemma}[Anchor existence and strict absorption]
\label{app:anchor-existence}
For every non-fresh band $j\ge 1$, the admissible anchor set in~\eqref{app:eq-anchor-rule} is nonempty and the selected anchor satisfies $\tau_j\le -10^{-5}$.
\end{lemma}

\begin{proof}
From the certified rates in Table~\ref{app:summary-local}, every policy $q\in\{2,\dots,7\}$ satisfies
\[
  c_q-2u_{q,3}>17,
  \qquad
  c_q-3u_{q,3}>14,
  \qquad
  c_7-8u_{7,8}>\frac{4}{5}.
\]
Together with $f_0>1/100$, $w_0=4$, and $w_k\ge 0$, setting $a=0$ and using $\min(1,x)\le x$ in the three cases of~\eqref{mh:eq-rho} gives
\[
  4+\rho_j(0)-w_j-C_j^{\mathrm{pre}}
  < \max\!\left\{-\frac{17}{100},\;-\frac{1}{125},\;-\frac{14}{100}\right\}
  < -10^{-5}.
\]
Thus $a=0$ is always admissible, the maximum in~\eqref{app:eq-anchor-rule} exists, and the selection rule directly enforces $\tau_j\le -10^{-5}$.
\end{proof}

\begin{table}[htbp]
\centering
\small
\renewcommand{\arraystretch}{1.1}
\begin{tabular}{crcccr}
\toprule
Bands $j$ & Count & Mode & $q_j$ & $\ell_j$ & $b_\kappa$\\
\midrule
$0$ & 1 & $\textsf{F}$ & 7 & --- & 3323 \\
$1$--$2$ & 2 & $\textsf{W}$ & 7 & --- & 551 \\
$3$--$78$ & 76 & $\textsf{C}$ & 7 & 4 & 3 \\
$79$--$136$ & 58 & $\textsf{C}$ & 6 & 3 & 4 \\
$137$--$162$ & 26 & $\textsf{C}$ & 5 & 3 & 4 \\
$163$--$190$ & 28 & $\textsf{C}$ & 4 & 2 & 2 \\
$191$--$197$ & 7 & $\textsf{C}$ & 3 & 2 & 4 \\
$198$--$200$ & 3 & $\textsf{W}$ & 2 & --- & 4 \\
\bottomrule
\end{tabular}
\caption{Eight-stage structure of the $201$-band schedule and certified centi-margins $b_\kappa\le\lfloor 100(50-\mathcal{E})\rfloor$.}
\label{app:table-plan}
\end{table}

\begin{proposition}[Verified rational policies and 201-band schedule]
\label{app:verified-all}
Exact integer-arithmetic evaluation \textup{(}all exponents being integer multiples of $10^{-13}$\textup{)} certifies that all six local policies satisfy every gate of Sections~\ref{sec:sketch} and~\ref{sec:proof-complete} with the margins in Table~\ref{app:summary-local}, and that the $201$-band schedule satisfies:
\begin{enumerate}[label=\textup{(\roman*)}]
  \item $\sum_{j=0}^{200}F_j=10^7$ with $F_j>0$, $\max_{j\ge 1}\tau_j\le -10^{-5}$, and $\sum_{j=0}^{200}f_j e_{q_j}>10^{-12}$;
  \item search-tree exponent $S_{201}=399586090575381/10^{13}<39.96$, giving terminal leaf exponent $10+S_{201}<49.96$;
  \item maximum cost exponent $E_{\mathrm{tot}}=499781816029056/10^{13}<49.98<50-1/100$ \textup{(}attained by $\mathcal{E}_{178}^{\mathrm{hist},\textsf{C}}$\textup{)}, confirming every stage margin $b_\kappa$ in Table~\ref{app:table-plan} and establishing $T_{\mathrm{core}}(N)=O(N^{50})$.
\end{enumerate}
\end{proposition}


\begin{thebibliography}{99}

\bibitem[Allamigeon et~al.(2018)Allamigeon, Benchimol, Gaubert, and Joswig]{allamigeon2018}
X.~Allamigeon, P.~Benchimol, S.~Gaubert, and M.~Joswig.
\newblock Log-barrier interior point methods are not strongly polynomial.
\newblock \emph{SIAM Journal on Applied Algebra and Geometry}, 2(1):140--178, 2018.

\bibitem[Allamigeon et~al.(2022)Allamigeon, Gaubert, and Vandame]{allamigeon2022}
X.~Allamigeon, S.~Gaubert, and N.~Vandame.
\newblock No self-concordant barrier interior point method is strongly polynomial.
\newblock In \emph{Proceedings of the 54th Annual ACM SIGACT Symposium on Theory of Computing (STOC)}, pages 515--528, 2022.

\bibitem[Babai(1986)]{babai1986}
L.~Babai.
\newblock On Lov\'asz' lattice reduction and the nearest lattice point problem.
\newblock \emph{Combinatorica}, 6(1):1--13, 1986.

\bibitem[Blum et~al.(1989)Blum, Shub, and Smale]{bss1989}
L.~Blum, M.~Shub, and S.~Smale.
\newblock On a theory of computation and complexity over the real numbers: NP-completeness, recursive functions and universal machines.
\newblock \emph{Bulletin of the American Mathematical Society (N.S.)}, 21(1):1--46, 1989.

\bibitem[Dadush et~al.(2024a)Dadush, Huiberts, Natura, and V\'egh]{dadush2024scaling}
D.~Dadush, S.~Huiberts, B.~Natura, and L.~A. V\'egh.
\newblock A scaling-invariant algorithm for linear programming whose running time depends only on the constraint matrix.
\newblock \emph{Mathematical Programming}, 204:135--206, 2024a.

\bibitem[Dadush et~al.(2024b)Dadush, Koh, Natura, Olver, and V\'egh]{dadush2024two}
D.~Dadush, Z.~K. Koh, B.~Natura, N.~Olver, and L.~A. V\'egh.
\newblock A strongly polynomial algorithm for linear programs with at most two nonzero entries per row or column.
\newblock In \emph{Proceedings of the 56th Annual ACM Symposium on Theory of Computing (STOC)}, pages 1561--1572, 2024b.

\bibitem[Dantzig(1951)]{dantzig1951}
G.~B. Dantzig.
\newblock Maximization of a linear function of variables subject to linear inequalities.
\newblock In T.~C. Koopmans, editor, \emph{Activity Analysis of Production and Allocation}, Cowles Commission Monograph 13, pages 339--347. Wiley, 1951.

\bibitem[Frank and Tardos(1987)]{frankTardos1987}
A.~Frank and \'E.~Tardos.
\newblock An application of simultaneous Diophantine approximation in combinatorial optimization.
\newblock \emph{Combinatorica}, 7(1):49--65, 1987.

\bibitem[Gr\"otschel et~al.(1988)Gr\"otschel, Lov\'asz, and Schrijver]{gls1988}
M.~Gr\"otschel, L.~Lov\'asz, and A.~Schrijver.
\newblock \emph{Geometric Algorithms and Combinatorial Optimization}.
\newblock Algorithms and Combinatorics, vol.~2. Springer, 1988.

\bibitem[Karmarkar(1984)]{karmarkar1984}
N.~Karmarkar.
\newblock A new polynomial-time algorithm for linear programming.
\newblock \emph{Combinatorica}, 4(4):373--395, 1984.

\bibitem[Khachiyan(1979)]{khachiyan1979}
L.~G. Khachiyan.
\newblock A polynomial algorithm in linear programming (in Russian).
\newblock \emph{Doklady Akademii Nauk SSSR}, 244(5):1093--1096, 1979.

\bibitem[Khachiyan(1980)]{khachiyan1980}
L.~G. Khachiyan.
\newblock Polynomial algorithms in linear programming (in Russian).
\newblock \emph{Zhurnal Vychislitel'noi Matematiki i Matematicheskoi Fiziki}, 20(1):51--68, 1980.

\bibitem[Klee and Minty(1972)]{kleeMinty1972}
V.~Klee and G.~J. Minty.
\newblock How good is the simplex algorithm?
\newblock In O.~Shisha, editor, \emph{Inequalities III}, pages 159--175. Academic Press, 1972.

\bibitem[Lenstra et~al.(1982)Lenstra, Lenstra, and Lov\'asz]{lll1982}
A.~K. Lenstra, H.~W. Lenstra, Jr., and L.~Lov\'asz.
\newblock Factoring polynomials with rational coefficients.
\newblock \emph{Mathematische Annalen}, 261(4):515--534, 1982.

\bibitem[Megiddo(1982)]{megiddo1982}
N.~Megiddo.
\newblock Is binary encoding appropriate for the problem-language relationship?
\newblock \emph{Theoretical Computer Science}, 19(3):337--341, 1982.

\bibitem[Megiddo(1983)]{megiddo1983}
N.~Megiddo.
\newblock Towards a genuinely polynomial algorithm for linear programming.
\newblock \emph{SIAM Journal on Computing}, 12(2):347--353, 1983.

\bibitem[Megiddo(1984)]{megiddo1984}
N.~Megiddo.
\newblock Linear programming in linear time when the dimension is fixed.
\newblock \emph{Journal of the ACM}, 31(1):114--127, 1984.

\bibitem[Nesterov and Nemirovskii(1994)]{nesterovNemirovskii1994}
Y.~Nesterov and A.~Nemirovskii.
\newblock \emph{Interior-Point Polynomial Algorithms in Convex Programming}.
\newblock SIAM, 1994.

\bibitem[OpenAI(2026)]{openai2026}
OpenAI.
\newblock Strongly polynomial linear programming.
\newblock Preprint, November 24, 2026.
\newblock \url{https://github.com/openai/math/blob/main/preprints/Strongly-polynomial-linear-programming-November-24-2026/paper.pdf}.

\bibitem[Renegar(1988)]{renegar1988}
J.~Renegar.
\newblock A polynomial-time algorithm, based on Newton's method, for linear programming.
\newblock \emph{Mathematical Programming}, 40(1--3):59--93, 1988.

\bibitem[Smale(1998)]{smale1998}
S.~Smale.
\newblock Mathematical problems for the next century.
\newblock \emph{The Mathematical Intelligencer}, 20(2):7--15, 1998.

\bibitem[Soleymani and Farina(2026)]{soleymaniFarina2026}
A.~Soleymani and G.~Farina.
\newblock A quasipolynomial algorithm for $\ell_\infty$ contractions.
\newblock \emph{arXiv:2610.30122}, 2026.

\bibitem[Spielman and Teng(2004)]{spielmanTeng2004}
D.~A. Spielman and S.-H. Teng.
\newblock Smoothed analysis of algorithms: Why the simplex algorithm usually takes polynomial time.
\newblock \emph{Journal of the ACM}, 51(3):385--463, 2004.

\bibitem[Tardos(1985)]{tardos1985}
\'E.~Tardos.
\newblock A strongly polynomial minimum cost circulation algorithm.
\newblock \emph{Combinatorica}, 5(3):247--255, 1985.

\bibitem[Tardos(1986)]{tardos1986}
\'E.~Tardos.
\newblock A strongly polynomial algorithm to solve combinatorial linear programs.
\newblock \emph{Operations Research}, 34(2):250--256, 1986.

\bibitem[Tarjan(1984)]{tarjan1984}
R.~E. Tarjan.
\newblock Efficient algorithms for network optimization.
\newblock In \emph{Proceedings of the International Congress of Mathematicians (Warsaw, 1983)}, vol.~2, pages 1619--1635. PWN/North-Holland, 1984.

\bibitem[Vavasis and Ye(1996)]{vavasisYe1996}
S.~A. Vavasis and Y.~Ye.
\newblock A primal-dual interior point method whose running time depends only on the constraint matrix.
\newblock \emph{Mathematical Programming}, 74(1):79--120, 1996.

\end{thebibliography}
\end{document}